\documentclass[num-refs]{wiley-article}
\usepackage{booktabs}
\usepackage{adjustbox}
\usepackage{siunitx}
\DeclareSIUnit{\instruction}{instruction}
\DeclareSIUnit{\address}{address}
\DeclareSIUnit{\Mvs}{Mv/s}
\DeclareSIUnit{\cycle}{cycle}
\usepackage{microtype}
\PassOptionsToPackage{hyphens}{url}
\usepackage{hyperref}
\usepackage{multirow}
\usepackage{xcolor}
\definecolor{ioblue}{HTML}{4C72B0}
\definecolor{comporange}{HTML}{DD8452}
\definecolor{valgreen}{HTML}{55A868}
\definecolor{fallgray}{HTML}{8C8C8C}
\hypersetup{
    colorlinks,
    linkcolor={red!50!black},
    citecolor={blue!50!black},
    urlcolor={black}
}
\newcommand*{\restartrowcolors}{%
  \ifhmode\unskip\fi
  \vadjust{%
    \global\rownum=0 %
  }%
}
\usepackage{tikz}
\usetikzlibrary{positioning,arrows.meta,shapes.geometric,fit,backgrounds,calc,decorations.pathreplacing}
\tikzset{
  stage/.style={rectangle, rounded corners=2pt, draw=black!55, thick,
    align=center, minimum height=9mm, minimum width=15mm, inner sep=3.5pt,
    font=\scriptsize, fill=#1},
  io/.style={stage=ioblue!18},
  comp/.style={stage=comporange!22},
  val/.style={stage=valgreen!20},
  fall/.style={stage=fallgray!22},
  flow/.style={-{Stealth[length=2mm]}, thick, black!65},
}
\usepackage{listings}
\usepackage[ruled,vlined,linesnumbered]{algorithm2e}
\usepackage[utf8]{inputenc}
\newcommand{\corpusSize}{20000}
\newcommand{\corpusRealFourChars}{11.0}
\newcommand{\corpusRealFourLenSeven}{9.7}
\newcommand{\corpusRandSixChars}{38.5}

\newcommand{\corpusRealSixChars}{23.2}
\newcommand{\corpusRealSixDC}{92.5}
\newcommand{\corpusRealSixVfour}{5.1}

\title{Parsing IP Addresses with AVX-512}

\author[1]{Daniel Lemire}
\author[1]{Yagiz Nizipli}

\corraddress{Daniel Lemire, Universit\'e du Qu\'ebec (TELUQ), Montreal, Quebec, H2S 3L5, Canada}
\corremail{daniel.lemire@teluq.ca}
\fundinginfo{Natural Sciences and Engineering Research Council of Canada, Grant Number: RGPIN-2024-03787}
\affil[1]{Universit\'e du Qu\'ebec (TELUQ), Montreal, Quebec, H2S 3L5, Canada}

\date{}

\begin{document}
\maketitle

\begin{abstract}
Networked software must routinely convert the string of an Internet
Protocol (IP) such as \texttt{192.168.0.1} into its binary value. Servers, routers, firewalls, log
processors, and URL parsers convert such strings continuously. Recent x64 processors have data parallel instructions (AVX-512) capable of processing 16-byte or 64-byte registers, loaded from arbitrarily sized short strings. 
We present functions that can parse IPv4 and IPv6 addresses with a handful of AVX-512 instructions. We present
an empirical comparison of the standard functions against our proposals. On recent Intel
and AMD processors with AVX-512 hardware, our routines parse an IP address an order of magnitude faster than the standard function \texttt{inet\_pton} on traffic-like input, retiring six times fewer instructions. Our work is deployed in the ada URL parser library used by the popular JavaScript runtime Node.js.
\keywords{IP address parsing, SIMD, AVX-512, network software, performance
counters}
\end{abstract}

\section{Introduction}%
\label{sec:intro}

An Internet Protocol (IP) address identifies a network interface. Version~4
(IPv4) addresses are 32-bit integers, conventionally written in
\emph{dotted-decimal} form as four decimal octets separated by dots, e.g.\
\texttt{93.184.216.34}. Version~6 (IPv6) addresses are 128-bit integers, written
as up to eight colon-separated groups of four hexadecimal digits, e.g.\
\texttt{2001:0db8:85a3:0000:0000:8a2e:0370:7334}, with abbreviation rules that
allow leading zeros to be dropped and a single run of zero groups to be
collapsed to \texttt{::}~\cite{rfc4291,rfc5952}.

Converting these strings to their binary values is one of the most
frequently executed parsing tasks in networked software. It happens whenever a
server accepts a connection and logs the client address, whenever a firewall or
router evaluates an access rule, whenever a resolver processes a numeric host,
and whenever a URL parser encounters a host that is an IP
literal~\cite{whatwgurl,nizipli2024parsing}.

The conversion is often delegated to the C standard library: to
\texttt{inet\_pton}, the older \texttt{inet\_aton}, or the higher-level
\texttt{getaddrinfo}. These same functions are used by other programming languages (e.g., Python).

Today, nearly all commodity processors have SIMD (Single Instruction Multiple Data) instructions to support data parallelism: these instructions work on wide registers. A single instruction can, for example, add or subtract 16~integers.
Historically, these instructions required loading a full register (e.g., 16~bytes) which is a problem when working with short strings.
Thankfully, all recent AMD processors and nearly all recent Intel server processors support the AVX-512 instruction sets in such a way that we can load arbitrary blocks of data into a 16-byte or 64-byte register.

Conveniently, an entire IPv4 address always fits within a
single \num{128}-bit (16~bytes) SIMD register, and an entire IPv6 address within a single
\num{512}-bit (64~bytes) register. Rather than walking the string, we can load the whole
address at once and process all of its characters in parallel, finding the separators, validating the digits, and assembling
the binary value with a few shuffles and multiply-adds.
We seek to show that, using AVX-512, we can parse IP addresses much more efficiently.

\section{Related Work}%
\label{sec:related}

Parsing text with SIMD instructions is an established technique. An essential idea is that byte-wise comparisons turn the input into
bitmasks that describe its structure. 
In the simplest case, we might find the location of commas by comparing blocks of 16~input characters with the comma character.
Shuffles, multiply-adds and mask
operations turn those masks and the input bytes into the parsed value, with no per-character branch.
For example, it is the foundation of the \texttt{simdjson} JSON parser~\cite{langdale2019parsing}, which
locates structural characters with SIMD comparisons before it inspects any value. 
Similarly, we can encode and decode base64 text using SIMD-based shuffles and 
multiply-add instructions~\cite{lemire2018faster}. Beyond text processing,
hand-tuned SIMD kernels for x86 processors have been studied together with an
analysis of their performance bottlenecks on x86 hardware: for
example, a fault-tolerant BLAS library written in AVX-512 assembly whose error
checks are fused into the computational kernels~\cite{zhai2023ftblas}, and a
K-means implementation whose fused kernels outperform the vendor-optimized
implementation of Intel's DAAL library~\cite{ouyang2023kfkmeans}. The \texttt{ada} URL
parser~\cite{adaurl,nizipli2024parsing} deployed in Node.js uses SIMD instructions to scan for tabulation and newline characters.
NLnet Labs'
\texttt{simdzone} DNS zone parser~\cite{simdzone,koekkoek2025dns} works in a manner similar to \texttt{simdjson} but is applied to the textual representation of DNS data.
Prior SIMD parsers for IP addresses themselves include Mu\l{}a's SSE IPv4 parser~\cite{mula2023ipv4}, the branchless SSE IPv4 kernel in \texttt{simdzone}, Adiga's AVX-512 IPv4 and IPv6 parsers~\cite{adiga2026ipv4} and Fors' AVX-512 IPv6 parser~\cite{fors2026ipv6}. We build on all of this prior work.

Our kernels differ from these in several respects. Mu\l{}a's and
\texttt{simdzone}'s IPv4 parsers rest on the observation that a dotted quad has
only \num{81} digit layouts, so that a perfect hash of the dot mask selects the
shuffle that aligns the digits; both load a fixed \num{16}~bytes, reading past
the end of the address, and infer the address length from the data. Adiga's
AVX-512 parser instead loads exactly the address with a masked load and computes
the digit placement: it compresses the dot positions, widens them to \num{32}-bit
lanes to take differences, permutes those into an expand mask, then compresses
the digits and re-expands them with zero padding before a VNNI multiply-add
reduces each octet. Our table-driven parser combines the two: like Mu\l{}a and \texttt{simdzone}
it selects one of \num{81} precomputed shuffles, but it obtains the layout
without a dot mask or a hash, by extracting one bit of a few characters with
\texttt{pext}, and it pairs the shuffle with Adiga's masked load and VNNI
reduction; every validity check is a single range comparison per lane, so that
the fast path has a single branch. Our table-free variant computes the
placement like Adiga's parser but with a shorter chain that stays in byte
lanes---compress the positions that follow a dot, then two shuffles, an
addition and a comparison---and feeds a single shuffle, with no expand and no
lookup table. For IPv6, Adiga's parser already loads the address into one \num{512}-bit
register with a colon-filled tail, translates and validates the hexadecimal
digits with a single table permutation, recovers the groups from a compressed
colon mask, folds the nibbles with a multiply-add and handles an embedded IPv4
quad in vector code; Fors's later parser follows the same outline with a
zero-filled tail and a scalar reparse for the embedded quad. Ours keeps that
outline but replaces the compress-and-expand of the digits by clamped gather
indices in byte lanes, keeps validation in mask registers, and reuses the
vectorized IPv4 path for the embedded quad. 

In practice, the conversion of IP addresses is delegated to the C standard library---to
\texttt{inet\_pton}, to the older \texttt{inet\_aton}, or to the
protocol-independent \texttt{getaddrinfo}---and many other language runtimes (such as Python)
call the same functions underneath. Widely used third-party implementations
include the pure-C \texttt{ipv6-parse}~\cite{jreppipv6}, the header-only C++
\texttt{ipaddress}~\cite{shaleevipaddress}, and Boost.Asio's
\texttt{make\_address} family~\cite{boostasio}. They differ in interface and in
strictness, but the implementation is typically to walk the string one character at a time.

\section{Problem Definition}%
\label{sec:problem}

We consider the \emph{presentation-to-numeric} conversion: given a byte string,
decide whether it is a valid textual IP address and, if so, produce the
corresponding integer in network byte order (most significant byte first). This
is the operation performed by the POSIX function \texttt{inet\_pton}.
Table~\ref{tab:abnf} gives the formal grammar of both families, as specified by
RFC~3986~\cite{rfc3986}.

\begin{table}[t]
\renewcommand{\arraystretch}{0.85}
  \rowcolors{1}{}{}%
  \caption{The formal grammar of textual IP addresses, in the ABNF notation of
  RFC~3986~\cite{rfc3986}. \texttt{DIGIT} is a decimal digit and
  \texttt{HEXDIG} a hexadecimal one; \texttt{\%x31-39} denotes a character
  range; \texttt{n(\dots)} repeats a group exactly \texttt{n} times and
  \texttt{*n(\dots)} at most \texttt{n} times; brackets mark an optional group.}%
  \label{tab:abnf}
  \centering
  \footnotesize\ttfamily
  \begin{tabular}{@{}l@{~}c@{~}r@{~}l@{~}l@{\quad}l@{}}\toprule
    \multicolumn{6}{@{}l}{\normalfont\itshape IPv4}\\
    IPv4address & = & \multicolumn{3}{@{}l@{\quad}}{dec-octet "." dec-octet "." dec-octet "." dec-octet} & \\
    dec-octet   & = & \multicolumn{3}{@{}l@{\quad}}{DIGIT}             & ; 0-9\\
                & / & \multicolumn{3}{@{}l@{\quad}}{\%x31-39 DIGIT}    & ; 10-99\\
                & / & \multicolumn{3}{@{}l@{\quad}}{"1" 2DIGIT}        & ; 100-199\\
                & / & \multicolumn{3}{@{}l@{\quad}}{"2" \%x30-34 DIGIT}& ; 200-249\\
                & / & \multicolumn{3}{@{}l@{\quad}}{"25" \%x30-35}     & ; 250-255\\
    \midrule
    \multicolumn{6}{@{}l}{\normalfont\itshape IPv6}\\
    IPv6address & = &                        &      & 6( h16 ":" ) ls32 & \\
                & / &                        & "::" & 5( h16 ":" ) ls32 & \\
                & / & [ h16 ]                & "::" & 4( h16 ":" ) ls32 & \\
                & / & [ *1( h16 ":" ) h16 ]  & "::" & 3( h16 ":" ) ls32 & \\
                & / & [ *2( h16 ":" ) h16 ]  & "::" & 2( h16 ":" ) ls32 & \\
                & / & [ *3( h16 ":" ) h16 ]  & "::" & h16 ":" ls32      & \\
                & / & [ *4( h16 ":" ) h16 ]  & "::" & ls32              & \\
                & / & [ *5( h16 ":" ) h16 ]  & "::" & h16               & \\
                & / & [ *6( h16 ":" ) h16 ]  & "::" &                   & \\
    h16         & = & \multicolumn{3}{@{}l@{\quad}}{1*4HEXDIG}                     & ; one hextet\\
    ls32        & = & \multicolumn{3}{@{}l@{\quad}}{( h16 ":" h16 ) / IPv4address} & ; low 32 bits\\
    \bottomrule
  \end{tabular}
\end{table}

A dotted-decimal IPv4 address is four decimal numbers, each in
$[0,255]$, separated by dots. In the strict form, each octet has one to three digits and no superfluous
leading zero: the string \texttt{192.168.0.1} is valid, but the string \texttt{192.168.00.1} is not because of the component \texttt{00}.
The result is a 32-bit integer: \texttt{93.184.216.34} becomes
$34 + 216 \times 2^8 + 184 \times 2^{16} 
+93 \times 2^{24}$ or 
\texttt{0x5DB8D822} in hexadecimal. The \texttt{dec-octet} rule of Table~\ref{tab:abnf}
encodes this restriction: its five alternatives enumerate the ranges
\numrange{0}{9}, \numrange{10}{99}, \numrange{100}{199}, \numrange{200}{249} and
\numrange{250}{255}, so that no octet exceeds \num{255} and no leading zero is
admitted.

A longer, historical
syntax---accepted by \texttt{inet\_aton} and required by the WHATWG URL
standard~\cite{whatwgurl}---also admits octal octets (a leading zero),
hexadecimal octets (a \texttt{0x} prefix), and addresses with fewer than four
parts, where the final part fills the remaining low-order bytes (so
\texttt{192.168.1} denotes \texttt{192.168.0.1} and \texttt{0x7f000001} denotes
\texttt{127.0.0.1}). A complete parser must handle both grammars. Yet, in practice, most strings follow the stricter syntax.
The WHATWG standard defines the format as Algorithm~\ref{alg:whatwg}.

The two grammars fix what our kernels replace, and the answer differs by
family. For IPv4 we implement the permissive grammar, as a URL parser must: the
SIMD fast path recognizes exactly the strict grammar of Table~\ref{tab:abnf},
on which its output is that of \texttt{inet\_pton}, and hands every other
string to a scalar implementation of Algorithm~\ref{alg:whatwg}. The combined
function is therefore a replacement for the WHATWG IPv4 parser and for
\texttt{inet\_aton}, and a strict superset of \texttt{inet\_pton}: it accepts
\texttt{192.168.00.1}, \texttt{0177.0.0.1}, \texttt{192.168.1} and
\texttt{0x7f000001}, all of which \texttt{inet\_pton} rejects. A caller that
wants \texttt{inet\_pton}'s semantics can treat a rejection by the fast path
as final, since the fast path accepts the strict grammar and nothing else. For
IPv6, \texttt{inet\_pton} and the WHATWG parser accept the same language---the
grammar of Table~\ref{tab:abnf}, with \texttt{::} compression and an embedded
dotted quad in strict decimal form, without brackets or zone identifier---so the
IPv6 kernel replaces either, and its scalar fallback matches
\texttt{inet\_pton}.

\begin{algorithm}[t]
  \footnotesize
  \SetArgSty{textnormal}
  \SetKwFunction{Num}{ParseNumber}
  \SetKwProg{Fn}{function}{:}{}
  \KwIn{a string $s$}
  \KwOut{a \num{32}-bit address, or \textsc{failure}}
  $(p_1,\dots,p_k) \gets$ split $s$ at each dot\;
  \lIf{$p_k$ is empty and $k>1$}{drop $p_k$ and set $k \gets k-1$}
  \lIf{$k>4$}{\Return \textsc{failure}}
  \For{$i \gets 1$ \KwTo $k$}{
    $n_i \gets \Num{$p_i$}$\;
    \lIf{$n_i$ is \textsc{failure}}{\Return \textsc{failure}}
  }
  \lIf{$n_i>255$ for some $i<k$}{\Return \textsc{failure}}
  \lIf{$n_k \ge 256^{\,5-k}$}{\Return \textsc{failure}}
  \Return $n_k + \sum_{i<k} n_i \cdot 256^{\,4-i}$\;
  \BlankLine
  \Fn{\Num{$t$}}{
    \lIf{$t$ is empty}{\Return \textsc{failure}}
    \eIf{$t$ begins with \texttt{0x} or \texttt{0X}}{
      $R \gets 16$ and drop the two leading characters\;
    }{
      \lIf{$|t|\ge 2$ and $t$ begins with \texttt{0}}{$R \gets 8$ and drop the leading character}
      \lElse{$R \gets 10$}
    }
    \lIf{$t$ is empty}{\Return $0$}
    \lIf{$t$ holds a character that is not a radix-$R$ digit}{\Return \textsc{failure}}
    \Return the value of $t$ read in radix $R$\;
  }
  \caption{The IPv4 parser of the WHATWG URL standard~\cite{whatwgurl},
  with the non-fatal validation errors elided. The standard states this
  syntax as a procedure rather than as a grammar, and the procedure is
  what conformance is measured against.}%
  \label{alg:whatwg}
\end{algorithm}

An IPv6 address is a 128-bit value written as eight 16-bit values (or \emph{hextets}), each made of up to four hexadecimal digits.
The hextets are
separated by colons. Two
abbreviations are standard~\cite{rfc4291}: leading zeros within a hextet may be
omitted, and exactly one maximal run of all-zero hextets may be replaced by a
double colon \texttt{::}. Thus \texttt{2001:db8::1} expands to
\texttt{2001:0db8:\allowbreak0000:0000:\allowbreak0000:0000:\allowbreak0000:0001}.
The final \num{32}~bits may
additionally be written as an embedded IPv4 dotted-quad
(e.g.\ \texttt{::ffff\allowbreak:192.\allowbreak168.1.1})~\cite{rfc4291}. The grammar is therefore more complex than the strict IPv4 syntax, as Table~\ref{tab:abnf} shows. A conforming
parser must validate colon placement, enforce the single-\texttt{::} rule,
bound the hextet count, and handle the embedded IPv4 tail. 

A parser handed an address with no sign
of its family can decide between them. A colon never occurs in an IPv4
address---neither in the strict grammar of Table~\ref{tab:abnf} nor in the
permissive forms of Algorithm~\ref{alg:whatwg}, which stop at the first
character that is not a digit in the applicable radix---whereas every IPv6
address contains at least one. Furthermore, it suffices to examine the first
\num{5}~characters: an IPv6 address begins either with \texttt{::} or with a
hextet of one to four hexadecimal digits followed by a colon
(\texttt{h16 = 1*4HEXDIG} in Table~\ref{tab:abnf}), so in any valid IPv6 string
the first colon lies at an index in $[0,4]$.

\section{AVX-512}%
\label{sec:avx512}

The x64 SIMD registers grew from \num{128}~bits (SSE, registers
\texttt{xmm0}--\texttt{xmm15}) to \num{256}~bits (AVX and AVX2, \texttt{ymm}) and
then to \num{512}~bits (AVX-512, \texttt{zmm0}--\texttt{zmm31}). A
\num{512}-bit register holds \num{64}~bytes, thirty-two~16-bit words,
sixteen~32-bit words, or eight~64-bit words.
One instruction may operate on
all of the elements at once. AVX-512 is a
family of extensions. The relevant ones for us are AVX-512F (the foundation),
AVX-512BW (byte and word operations), AVX-512VL (which enables \num{128}-bit and
\num{256}-bit registers), AVX-512VBMI (byte permutations), AVX-512VBMI2 (byte
compress and expand) and AVX-512VNNI (byte dot products), together with GFNI
(the Galois-field instructions, of which we use one) and the scalar BMI2
instructions. All of these are present on Intel server processors since Ice
Lake and on AMD processors since Zen~4. It is convenient to require these extensions because older AVX-512 hardware suffered from frequency licensing: using AVX-512 instructions would trigger a systematic reduction of the CPU clock frequency. Requiring AVX-512VBMI2 both gives us better instructions and avoids those weaker implementations.

AVX-512 adds eight mask registers (\texttt{k0}--\texttt{k7}) holding up to
\num{64}~bits, one bit per element of a vector register. A byte comparison such as
\texttt{vpcmpb} writes its \num{64}-bit answer directly into a mask register. 
 Moving a value between a mask register and a general-purpose
register (\texttt{kmov}) costs at least one cycle. 
Mask registers have their own logic instructions (\texttt{kor}, \texttt{kand},
\texttt{knot}, \texttt{kandn}) and their own test instruction (\texttt{ktest}).
Thus a chain of predicates can be
computed and combined without ever leaving the mask domain.
It may still be useful to move a mask value to a general-purpose register.
Indeed, the instructions \texttt{bzhi} (zero the bits above a given
position), \texttt{popcnt} (count the set bits) and
\texttt{tzcnt} (count the trailing zero bits, i.e., locate the
first set bit) only operate on general-purpose registers.

Almost every AVX-512 instruction can additionally take a mask register as a
predicate. Under \emph{zero masking} the elements whose mask bit is clear are set
to zero; under \emph{merge masking} they keep the value of a third,
\emph{merge} operand.

A plain SIMD load reads a full register. Loading a \num{15}-byte string into a
\num{16}-byte register therefore reads one byte past the string, and loading a
short string into a \num{64}-byte register may read dozens of bytes past it.  The masked load
(\texttt{vmovdqu8} under a mask) removes the problem: it reads exactly the bytes
whose mask bit is set and never touches the others. The mask itself is one
\texttt{bzhi} instruction, which clears every bit at or above a given index.
Combined with merge masking, the same instruction may also fill the remainder of a register with other chosen values.

A \emph{shuffle} moves bytes within a register according to a vector of indices:
the output byte at position~$i$ is the input byte whose position is given by
index~$i$.  Different instructions can produce a shuffle. The \texttt{vpshufb} instruction works within each
\num{128}-bit lane of the register, and an index whose high bit is set produces a
zero byte. The
\texttt{vpermb} (AVX-512VBMI) instruction permutes bytes across the whole
\num{512}-bit register, so it is a \num{64}-entry lookup table. The \texttt{vpermi2b} instruction 
takes two source registers and uses the low seven bits of each index, giving a
\num{128}-entry table.

The AVX-512VBMI2 instruction \texttt{vpcompressb} takes a mask and packs the
selected bytes into the low lanes of the output, in order and without gaps.

Two instructions do
a weighted sum on bytes. The  \texttt{vpmaddubsw} instruction multiplies each unsigned byte
of one operand by the corresponding signed byte of the other and adds \emph{adjacent
pairs} of products into \num{16}-bit words. For example, with the weights $(16,1)$ it folds two
hexadecimal digits into a byte, and with $(10,1)$ two decimal digits into a
number. The AVX-512VNNI instruction \texttt{vpdpbusd} goes further: it multiplies
four bytes against four bytes and accumulates the four products into a single
\num{32}-bit lane.

The truncating move \texttt{vpmovwb} writes the low byte of each word to a
half-width destination, and it accepts a memory operand, so a truncation and a
masked store are a single instruction. The \texttt{vpternlogd} instruction computes an arbitrary Boolean function
of three vector operands, specified as its \num{8}-bit truth table; it collapses
any two of \texttt{and}, \texttt{or}, \texttt{xor} and \texttt{andnot} into one
instruction, and we use it to fold a guard against out-of-range bytes into the
same scan that checks for non-hexadecimal characters. The GFNI instruction
\texttt{gf2p8affineqb} multiplies every byte, seen as a vector of eight bits,
by an $8\times8$ bit matrix: each result bit is the parity of the byte masked by
one row. We use it to turn flag bits into byte constants. Finally, the scalar
BMI2 instruction \texttt{pext} gathers the bits of a \num{64}-bit word
selected by a mask into the low bits of its result.

When programming in C or C++, we may use intrinsic functions to avoid writing assembly. For example, the instruction \texttt{vmovdqu8} corresponds to the intrinsic \texttt{\_mm\_mask\_\allowbreak loadu\_\allowbreak epi8}. Table~\ref{tab:avx512} lists the main instructions we use with a corresponding intrinsic.  

\begin{table}
  \caption{The main instructions used by our parsers, with an Intel intrinsic
  function that stands for each and the instruction-set extension that
  introduced it. Each intrinsic is given at one register width and has
  counterparts at the others; the \texttt{maskz\_} and \texttt{mask\_} prefixes
  select zero masking and merge masking. Some instructions, such as \texttt{vpshufb}, have more than one intrinsic and appear in more than one instruction set (for example AVX-512BW).}%
  \label{tab:avx512}
  \centering
  \begin{tabular}{@{}l >{\raggedright\arraybackslash}p{0.30\textwidth} l >{\raggedright\arraybackslash}p{0.29\textwidth}@{}}
    \toprule
    Instruction & Intrinsic & Extension & Description\\
    \midrule
    \texttt{vmovdqu8} & \texttt{\_mm\_mask\_loadu\_epi8} & AVX-512BW+VL & Masked load of selected bytes.\\
    \texttt{vpcmpb}, \texttt{vpcmpub} & \texttt{\_mm\_cmpeq\_epi8\_mask} & AVX-512BW+VL & Byte compare into a mask.\\
    \texttt{vpmovb2m} & \texttt{\_mm512\_movepi8\_mask} & AVX-512BW & Byte sign bits into a mask.\\
    \texttt{vpshufb} & \texttt{\_mm\_shuffle\_epi8} & SSSE3 & Byte shuffle within a lane.\\
    \texttt{vpermb} & \texttt{\_mm512\_permutexvar\_epi8} & AVX-512VBMI & Byte shuffle: a \num{64}-entry table.\\
    \texttt{vpermi2b} & \texttt{\_mm512\_permutex2var\_epi8} & AVX-512VBMI & Byte shuffle: a \num{128}-entry table.\\
    \texttt{vpcompressb} & \texttt{\_mm512\_maskz\_compress\_epi8} & AVX-512VBMI2 & Pack selected bytes into low lanes.\\
    \texttt{vpmaddubsw} & \texttt{\_mm\_maddubs\_epi16} & SSSE3 & Multiply bytes, add pairs to words.\\
    \texttt{vpdpbusd} & \texttt{\_mm\_dpbusd\_epi32} & AVX-512VNNI & Dot product of four byte pairs.\\
    \texttt{vpmovwb} & \texttt{\_mm256\_mask\_\allowbreak cvtepi16\_storeu\_epi8} & AVX-512BW+VL & Truncate words to bytes, then store.\\
    \texttt{vptestnmb} & \texttt{\_mm\_mask\_testn\_epi8\_mask} & AVX-512BW+VL & Bytes with no bit in common, into a mask.\\
    \texttt{gf2p8affineqb} & \texttt{\_mm\_gf2p8affine\_epi64\_epi8} & GFNI & Bit-matrix transform of every byte.\\
    \texttt{vpternlogd} & \texttt{\_mm512\_ternarylogic\_epi32} & AVX-512F & Boolean function of three operands.\\
    \texttt{vpaddb}, \texttt{vpsubb} & \texttt{\_mm\_add\_epi8}, \texttt{\_mm\_sub\_epi8} & SSE2 & Byte addition and subtraction.\\
    \texttt{vpmaxsb} & \texttt{\_mm256\_max\_epi8} & AVX2 & Signed byte maximum, for clamping.\\
    \texttt{kor}, \texttt{kortest}, \texttt{kmov} & \texttt{\_kor\_mask16}, \texttt{\_kortestc\_mask16\_u8} & AVX-512F & Mask logic, tests and mask-scalar moves.\\
    \texttt{bzhi} & \texttt{\_bzhi\_u32} & BMI2 & Clear the bits from an index up.\\
    \texttt{pext} & \texttt{\_pext\_u64} & BMI2 & Gather the bits selected by a mask.\\
    \texttt{popcnt} & \texttt{\_mm\_popcnt\_u32} & POPCNT & Count the set bits of a mask.\\
    \bottomrule
  \end{tabular}\restartrowcolors
\end{table}

\section{AVX-512 Parsing Algorithms}%
\label{sec:algorithms}

We have three AVX-512 parsers: a table-driven IPv4 parser, a table-free IPv4 parser, and an IPv6 parser that uses a small translation table but no layout table. Implementations are in Appendix~\ref{sec:appendix}.

\subsection{SIMD IPv4 Parsing}%
\label{sec:simd-ipv4}

A dotted-decimal
address occupies at most \num{15}~bytes---so it fits in a single \num{128}-bit
register. It is made of four
octets. Since each octet has one to three digits, there are only $3^4 = 81$
possible layouts, or \emph{shapes} $(a,b,c,d)$, the digit counts of the four
octets. Thus we may use a table lookup: we read the shape off a few characters
of the string, and a table gives a precomputed \num{16}-byte shuffle pattern
that moves the digits of each octet into fixed lanes. A weighted sum then
reduces each octet's digits to its value, and a range check on every lane
validates the address. The whole address is parsed with no per-digit loop.

\begin{figure*}
  \centering
  \begin{tikzpicture}[node distance=5mm and 4.5mm]
    \node[io]   (load)  {masked load\\exactly \texttt{len}\,B};
    \node[comp] (shape) [above=5mm of load] {bit~4 of 7 chars\\\texttt{pext} $\rightarrow$ shape};
    \node[comp] (sel)   [right=of shape] {\texttt{select}\\$\rightarrow$ pattern};
    \node[comp] (shuf)  [right=of load]  {shuffle\\place digits};
    \node[comp] (vnni)  [right=of shuf]  {VNNI \texttt{dpbusd}\\$\times\{100,10,1,0\}$};
    \node[val]  (chk)   [right=of vnni]  {per-lane\\range check};
    \node[io]   (out)   [right=of chk]   {32-bit\\value};
    \node[fall] (fb)    [below=6mm of shuf] {scalar fallback (octal / hex / short / $>$15\,B)};
    \foreach \a/\b in {load/shuf,shape/sel,shuf/vnni,vnni/chk,chk/out}
      \draw[flow] (\a) -- (\b);
    \draw[flow] (sel) -- (shuf);
    \draw[flow, fallgray] (load.south) |- (fb.west);
    \draw[flow, fallgray] (fb.east) -| (out.south);
  \end{tikzpicture}
  \caption{The table-driven AVX-512 IPv4 pipeline. The shape is computed in the
  general-purpose registers while the vector load is in flight. Blue:
  load/store; orange: compute; green: validation.}%
  \label{fig:ipv4pipe}
\end{figure*}
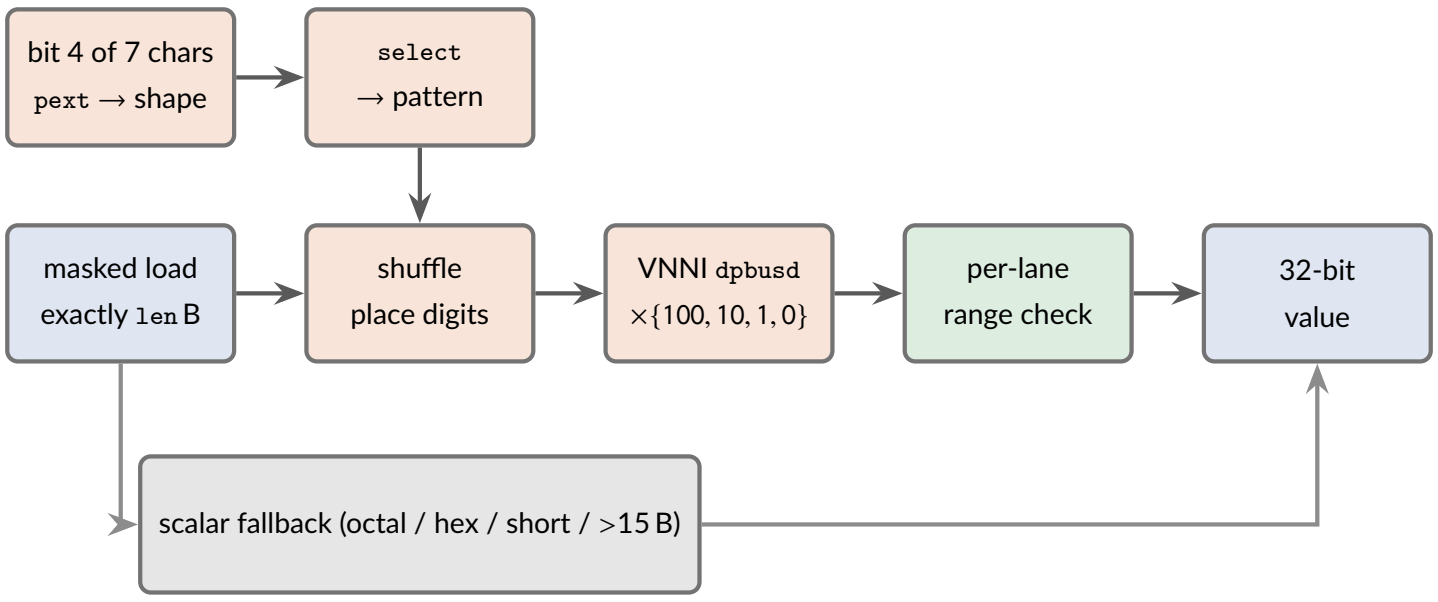

Our table-driven parser (Figure~\ref{fig:ipv4pipe}) proceeds in four steps.
\begin{enumerate}
  \item \emph{Masked load.} An AVX-512 masked load
    (\texttt{\_mm\_maskz\_loadu\_epi8}) reads exactly \texttt{len} bytes and
    zeroes the remaining lanes. Reading only \texttt{len} bytes avoids any
    over-read past the string.
  \item \emph{The shape, from the characters.} Bit~4 of an ASCII digit
    (\texttt{0x30}--\texttt{0x39}) is set and that of the dot (\texttt{0x2E})
    is clear. Two overlapping \num{4}-byte loads give characters \num{0}
    to~\num{6}, and the BMI2 instruction \texttt{pext}, which gathers the bits
    of its first operand selected by a mask, extracts bit~4 of characters
    \num{1}, \num{3}, \num{4}, \num{5} and~\num{6}: these five bits determine $a$
    and~$b$ in every valid address. Likewise, bit~4 of characters
    $\texttt{len}-4$ and $\texttt{len}-2$, taken from one \num{4}-byte load
    ending before the last character, determines~$d$; then
    $c=\texttt{len}-3-a-b-d$. A \emph{select} table indexed by the five head
    bits, the length and the two tail bits ($32\times9\times4$ bytes) names one
    of the \num{81} patterns, or a \emph{poison} pattern when no shape matches.
    These loads and the two \texttt{pext} run in the general-purpose registers
    while the vector load is in flight, so the vector side waits only for the
    pattern. The tables total \num{2.5}~kB: \num{1152}~bytes for the select
    table and $82\times16$ bytes of patterns.
    The use of \texttt{pext} on bit~4 of the characters builds on work by
    Giuseppe Cesarano on the ada library for AVX2 processors. A reviewer of this
    paper suggested a different use of \texttt{pext}, as a perfect hash of the
    dot positions, $\texttt{pext}(p, \texttt{0xB728}) \oplus (p +
    \texttt{0x10})$ where $p$ is the dot mask with a terminator bit: its low
    byte separates the \num{81} layouts. Reading the bits from the characters
    goes one step further, since it does not wait for the dot mask, which
    must cross from a mask register to a general-purpose register. On every
    processor with the AVX-512 extensions our kernels need (Intel since Ice
    Lake, AMD since Zen~4), \texttt{pext} is a single micro-operation with a
    latency of three cycles~\cite{abel2019uops,fog2025instructions}; it is
    microcoded and much slower only on AMD processors before Zen~3, which lack
    AVX-512 altogether.
  \item \emph{Shuffle and VNNI reduce.} We subtract \texttt{`0'} from every
    lane, and a \texttt{pshufb} by the pattern places each octet in its own
    \num{32}-bit lane as the bytes $[\text{hundreds},\text{tens},\text{ones},
    \text{dot}]$: the first octet in the highest lane, the last in the lowest.
    Lanes an octet does not use hold \texttt{0x80} in the pattern, which
    \texttt{pshufb} turns into a zero for free, so a one- or two-digit octet is
    padded on the left at no cost. The dot that follows an octet lands in the
    fourth byte, with weight zero. A single VNNI dot-product
    (\texttt{\_mm\_dpbusd\_epi32}) then multiplies these bytes by the weights
    $\{100,10,1,0\}$ and sums each octet into its \num{32}-bit lane. A final byte
    shuffle gathers the four low bytes, in network order, into the \num{4}-byte
    result, which a \texttt{vmovd} stores.
  \item \emph{Validation, one range per lane.} Every pattern the parser can
    reach---whatever the input---is either the poison pattern or places each of
    the \texttt{len} characters in exactly one lane. Validity is therefore a
    per-lane range check: a digit lane must hold \num{0} to~\num{9}, or \num{1}
    to~\num{9} for the leading digit of a multi-digit octet (no leading zero); a
    dot lane must hold exactly the dot, $\texttt{`.'}-\texttt{`0'} =
    \texttt{0xFE}$; and an unused lane holds a zero, which passes. If the bits
    read by \texttt{pext} suggest the wrong shape, as they may for an invalid
    string, every character is still checked against the role the pattern gives
    it, and the string is rejected. The lower bounds are not stored: bits~4
    and~5 of a pattern byte, which \texttt{pshufb} ignores, flag a leading digit
    and a dot, and one \texttt{gf2p8affineqb} turns them into the bounds
    \num{1} and~\texttt{0xFE}. The upper bound is a constant, since the dots are
    always in the same three lanes. A last test rejects an octet above
    \num{255} (a nonzero byte above the low byte of its sum). The three tests
    produce masks that are combined under write masks, so the fast path ends
    with a single branch. The properties of the tables are proven when they are
    built, at compile time: a table that violates one does not compile. We also
    compared the parser against an independent reference on all $2^{32}$
    addresses and on about \num{780}~million adversarial strings, with the input
    placed against an unmapped page.
\end{enumerate}
\begin{figure}[tp]
  \centering
  \adjustbox{max width=\columnwidth, max totalheight=0.78\textheight}{\input{figures/ipv4-table.tikz.tex}}
  \caption{The table-driven AVX-512 IPv4 kernel on \texttt{192.168.0.1}.
  Orange lanes carry digits, blue lanes dots or results, grey lanes the
  padding and unused lanes, and green the reduced octets.}%
  \label{fig:ipv4-table}
\end{figure}

As an example (Figure~\ref{fig:ipv4-table}), \texttt{192.168.0.1} has
$\texttt{len}=\num{11}$. Characters \num{1}, \num{3}, \num{4}, \num{5}
and~\num{6} are \texttt{9}, \texttt{.}, \texttt{1}, \texttt{6} and~\texttt{8},
so the head bits are $1,0,1,1,1$, that is $h=\num{29}$, which stands for
$a=b=3$. Characters \num{7} and~\num{9} are dots, so the tail bits are zero, which
stands for $d=1$, and $c=11-3-3-3-1=1$. The pattern of shape $(3,3,1,1)$ places
the digits of the four octets in lanes $[0,1,2]$, $[4,5,6]$, $[8]$ and~$[10]$
of the string, and its three dot lanes read characters \num{3}, \num{7}
and~\num{9}; the dot product yields $(192,168,0,1)$; and every lane is in
range, so the address is accepted.

Unusual-but-valid forms (octal, hexadecimal, fewer than four
parts, or longer than \num{15}~bytes) are delegated to the scalar WHATWG
parser (Section~\ref{sec:problem}). In practice, this path is rarely used.

The table lookup is fast but requires \num{2.5}~kB of read-only data. For a
program that parses addresses continuously---a DNS zone loader, a log
processor---it might be a good design, since the tables stay resident in CPU
cache. Unfortunately, it might be a poor choice in common cases. In a URL
parser most hosts are domain names and never reach the IPv4 routine at
all~\cite{nizipli2024parsing}, so the tables would be evicted between uses and
every parse would pay a cache miss---two, in fact, one after the other, since
the select table names the pattern.

At the cost of a few additional instructions, we designed a variant that
\emph{computes} the digit placement rather than looking it up. The load fills
the lanes past the string with dots, and one comparison, restricted to lanes
\num{0} to~\texttt{len}, yields the dots of the address together with a
terminator at position \texttt{len}. We \emph{compress} the vector
$[1,2,\dots,16]$ by this mask with the \texttt{vpcompressb} instruction: when
there are exactly three dots, the first four bytes are the positions just
past the four delimiters, $e_0,\dots,e_3$---where the next octet would
start---and the fifth is zero. For \texttt{192.168.0.1}, we
get $4, 8, 10, 12$. One \texttt{pshufb} and one addition then turn these ends
into, for each octet, the sources of its hundreds, tens and ones digits,
$e-4$, $e-3$ and $e-2$, together with the position $S$ where the octet starts:
the previous $e$, or the fifth byte (zero) for the first octet. A second \texttt{pshufb} of that vector gives, for each octet, the vector
$[S,S,S,e-4]$, and a signed comparison of the two vectors decides, lane by lane,
whether a digit source lies inside its octet and, in the fourth lane, whether
the octet has at most three digits. A \texttt{pshufb} under that mask gathers
the digits; the lanes left out take a fill value instead: zero for a missing
hundreds or tens digit, and \texttt{0xFF} for a missing ones digit or an
over-long octet, which no digit can be. The same VNNI dot product as in the
table-driven kernel reduces the octets. Thus, we have replaced the table lookup
with a handful of AVX-512 instructions.
Figures~\ref{fig:ipv4-tf-index} and~\ref{fig:ipv4-tf-gather} trace the same
address through the two halves of this table-free variant.

The table-free variant validates the address with the same kind of per-lane
range check, every lane in $[\ell,9]$, without a table.

\begin{enumerate}
  \item \emph{Digits.} Each digit lane holds a character of the string minus
    \texttt{`0'}; a character that is not a digit, the dot included, falls
    outside $[0,9]$. The fourth lane of each octet holds its first character,
    so it is checked too.
  \item \emph{Octet lengths.} An empty octet, such as in \texttt{192..0.1},
    leaves its ones lane at the fill value \texttt{0xFF}, and so does an octet
    of four digits or more, through the fourth lane.
  \item \emph{Dot count.} With a fourth dot, the fifth compressed byte is no
    longer zero, and the first octet's start moves past its end; with fewer than
    three dots, the last octet's end is zero. Either way, some lane takes the
    fill value.
  \item \emph{Leading zeros.} The lower bound $\ell$ is \num{1} on the hundreds
    and tens lanes whose source is the octet's start---the leading digit of a
    multi-digit octet---and \num{0} elsewhere: one comparison of the two index
    vectors and one \emph{and}.
  \item \emph{Range.} A \texttt{vpternlogd} ors the octet sums, shifted left
    by four bits, into the upper bytes of their lanes, so that an octet above
    \num{255} puts a byte of at least \texttt{0x10} there, and fails the same
    test.
\end{enumerate}

All five conditions are one range test on sixteen lanes, which ends the
routine with a single branch, exactly as in the table-driven kernel. Any
failure---and likewise an address longer than \num{15}~bytes---falls back to
the same scalar WHATWG parser, which accepts the octal, hexadecimal and short
forms. Besides the input, the kernel reads only twelve \num{16}-byte constants.
We verified it as we verified the table-driven kernel: on all $2^{32}$
addresses and on the same adversarial strings.

\begin{figure}[tp]
  \centering
  \resizebox{\columnwidth}{!}{\input{figures/ipv4-tablefree-index.tikz.tex}}
  \caption{The table-free AVX-512 IPv4 kernel, first half: turning the dot
  positions into gather indices, again on \texttt{192.168.0.1}.}%
  \label{fig:ipv4-tf-index}
\end{figure}

\begin{figure}[tp]
  \centering
  \resizebox{\columnwidth}{!}{\input{figures/ipv4-tablefree-gather.tikz.tex}}
  \caption{The table-free AVX-512 IPv4 kernel, second half: the gather, the
  reduction and the range check.}%
  \label{fig:ipv4-tf-gather}
\end{figure}

\subsection{SIMD IPv6 Parsing}%
\label{sec:simd-ipv6}

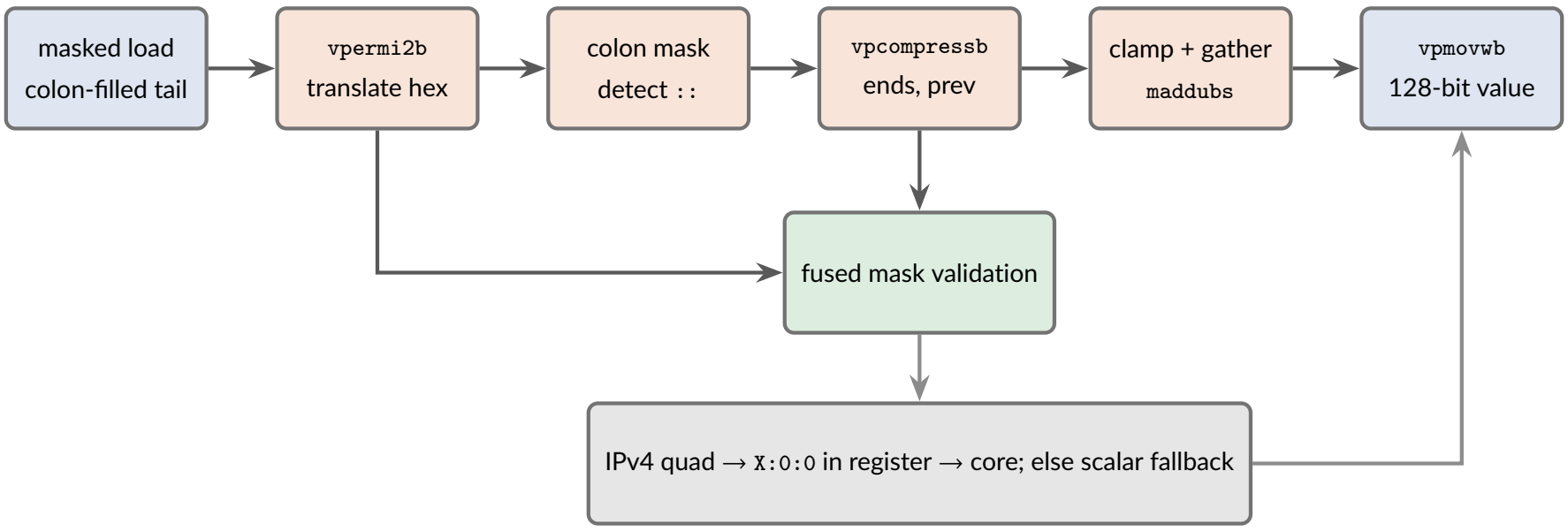
\begin{figure*}
  \centering
  \begin{tikzpicture}[node distance=5.5mm and 5mm]
    \node[io]   (load)  {masked load\\colon-filled tail};
    \node[comp] (xlate) [right=of load] {\texttt{vpermi2b}\\translate hex};
    \node[comp] (colon) [right=of xlate] {colon mask\\detect \texttt{::}};
    \node[comp] (offs)  [right=of colon] {\texttt{vpcompressb}\\ends, prev};
    \node[comp] (gath)  [right=of offs]  {clamp + gather\\\texttt{maddubs}};
    \node[io]   (out)   [right=of gath]  {\texttt{vpmovwb}\\128-bit value};
    \node[val]  (valid) [below=6mm of offs] {fused mask validation};
    \node[fall] (fb) [below=5mm of valid] {IPv4 quad $\rightarrow$ \texttt{X:0:0} in register $\rightarrow$ core; else scalar fallback};
    \foreach \a/\b in {load/xlate,xlate/colon,colon/offs,offs/gath,gath/out}
      \draw[flow] (\a) -- (\b);
    \draw[flow] (xlate.south) |- (valid.west);
    \draw[flow] (offs) -- (valid);
    \draw[flow, fallgray] (valid) -- (fb);
    \draw[flow, fallgray] (fb.east) -| (out.south);
  \end{tikzpicture}
  \caption{The AVX-512 IPv6 pipeline. A masked load merges \texttt{`:'} into the
  bytes past the address, so the terminator is a real colon and the compress mask
  never leaves a mask register. One \num{128}-entry \texttt{vpermi2b} both
  translates hexadecimal characters to nibbles and, via the sign bit, flags every
  invalid byte. Compressing the colon mask yields each group's end and the
  delimiter before it; with a \texttt{::}, each output slot picks its field
  directly. Clamping the four per-group indices against the preceding delimiter
  makes short groups read zeros without a write mask, and a multiply-add followed
  by \texttt{vpmovwb} folds the nibbles into \num{16}~bytes and stores them.
  Validation is a disjunction of mask compares. An embedded IPv4 quad is parsed
  by the table-driven IPv4 kernel and replaced, in the register, by
  \texttt{0:0}; the same core parses the result and the four bytes of the quad
  are patched in; a quad that cannot be settled this way uses the scalar
  fallback. A dot-free string that fails validation is invalid.}%
  \label{fig:ipv6pipe}
\end{figure*}

IPv6 is harder than IPv4 on every count: a hextet holds one to four hexadecimal
digits rather than one to three decimal ones, a run of zero hextets may be
elided as \texttt{::} anywhere in the address, and the last \num{32} bits may be
written as a dotted quad. There is no small set of layouts to hash. Still, an
address occupies at most \num{45}~bytes and therefore fits in one \num{512}-bit
register, so the whole address can be examined at once. Our parser has two SIMD arms over an eight-element description of the groups,
sharing a gather-and-fold tail, with a scalar reference behind them for the cases they cannot settle. Figure~\ref{fig:ipv6pipe} shows the
pipeline. Throughout, $n$ denotes the address length.

\paragraph{Load with a colon-filled tail.}
A masked load reads the $n$ address bytes and \emph{merges} the character
\texttt{`:'} into the remaining lanes. This costs nothing---the merge value is a
register operand of the same instruction---and it makes the synthetic terminator
free: the byte at position $n$ is now a real colon, so the colon bitmask
$C = \{\,i : v_i = \texttt{`:'}\,\}$ obtained from one byte compare already
delimits the last group. A zero-filled tail would instead require setting bit
$n$ of the mask in a general-purpose register (\texttt{kmov}, \texttt{bts},
\texttt{kmov}), a round trip of several cycles in front of
\texttt{vpcompressb}, the longest-latency instruction in the parse.

\paragraph{Translate and validate in one operation.}
A single \texttt{vpermi2b} over a \num{128}-entry table maps each byte to its
hexadecimal value and every non-hexadecimal byte to \texttt{0x80}, a value whose
sign bit is set. We call the resulting vector $\textit{nib}$, since each of its
valid bytes holds a nibble (a \num{4}-bit value); in the code of
Appendix~\ref{sec:code-ipv6} it is the variable \texttt{nib}. One
\texttt{vpmovb2m} then flags all invalid characters at once.
This fuses translation and validation, which is why it beats an arithmetic
translate followed by separate range checks. Because \texttt{vpermi2b} uses only
the low seven index bits, a byte such as \texttt{0xC1} would alias \texttt{`A'};
we fold the guard into the same scan with one \texttt{vpternlogd} computing
$\textit{nib} \mathbin{|} (v \mathbin{\&} \texttt{0x80})$, so on the uncompressed arm a single
sign-bit scan covers both hazards (the \texttt{::} arm tests the sign bits of
$v$ separately). Colons translate to zero
rather than to \texttt{0x80}; validation cannot see the difference, since the
non-hexadecimal check already excludes the colon positions, and the zero is put
to use below.

\paragraph{Group boundaries from the colon mask.}
Compressing the constant vector $[0,1,\dots,63]$ by the mask $C$
(\texttt{vpcompressb}) yields in lane $i$ the byte offset $q_i$ of the $i$-th
colon. For an address written out in full, group~$i$ occupies the bytes strictly
between $q_{i-1}$ and $q_i$, so the vector of group ends is the compressed vector
itself and the vector of preceding delimiters is that same vector shifted up one
lane, with $-1$ in lane~0. A single byte subtraction gives every group's width,
offset by one---an offset the bounds below absorb---and both arms of the parser
need nothing else: the eight-element pair
$(\textit{end}, \textit{prev})$ is the complete description of the address's
layout.

\begin{figure}[tp]
  \centering
  \adjustbox{max width=\columnwidth, max totalheight=0.78\textheight}{\input{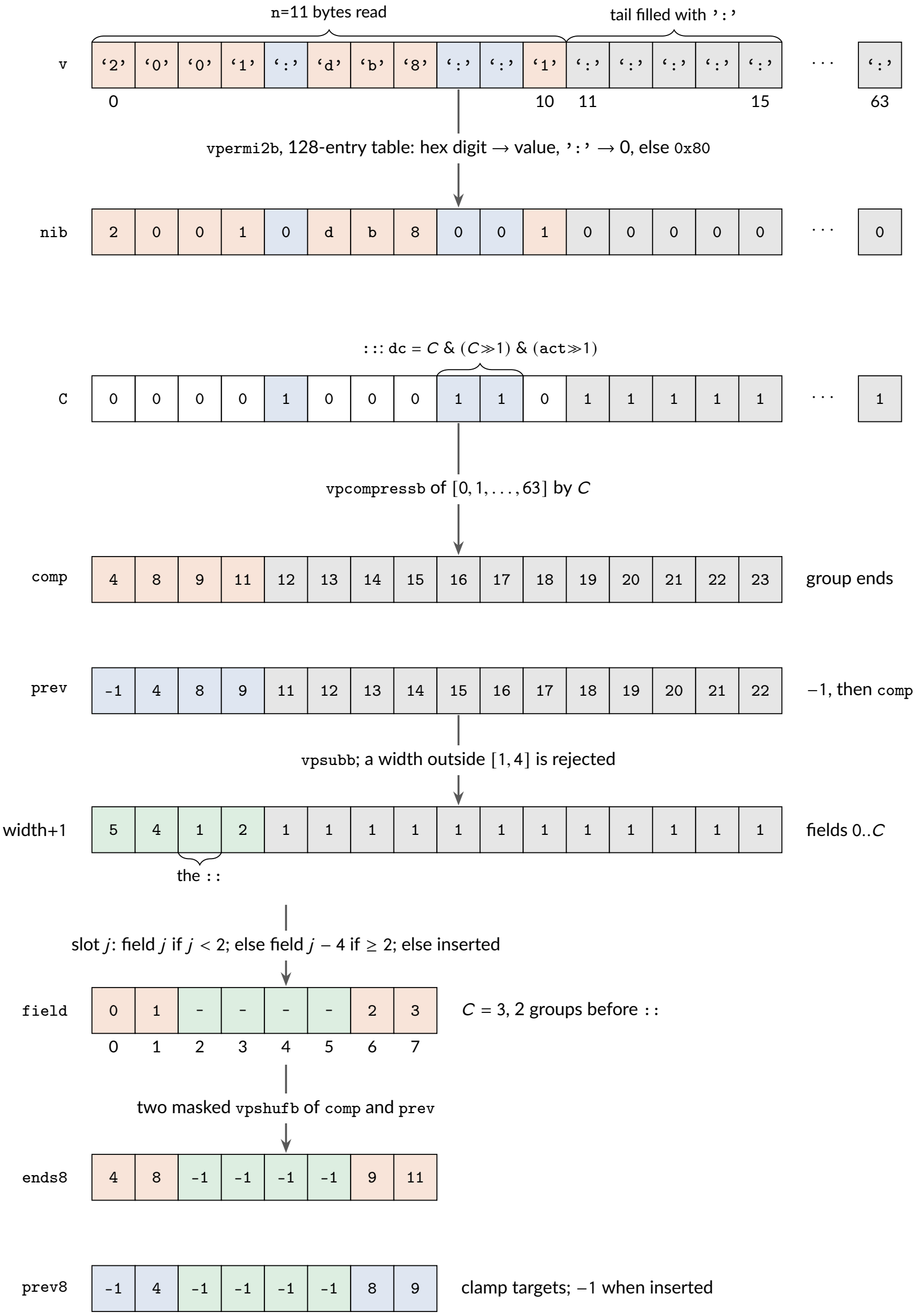}}
  \caption{The AVX-512 IPv6 kernel on \texttt{2001:db8::1} (first half of the processing).}%
  \label{fig:ipv6-layout}
\end{figure}

\begin{figure}[tp]
  \centering
  \resizebox{\columnwidth}{!}{\input{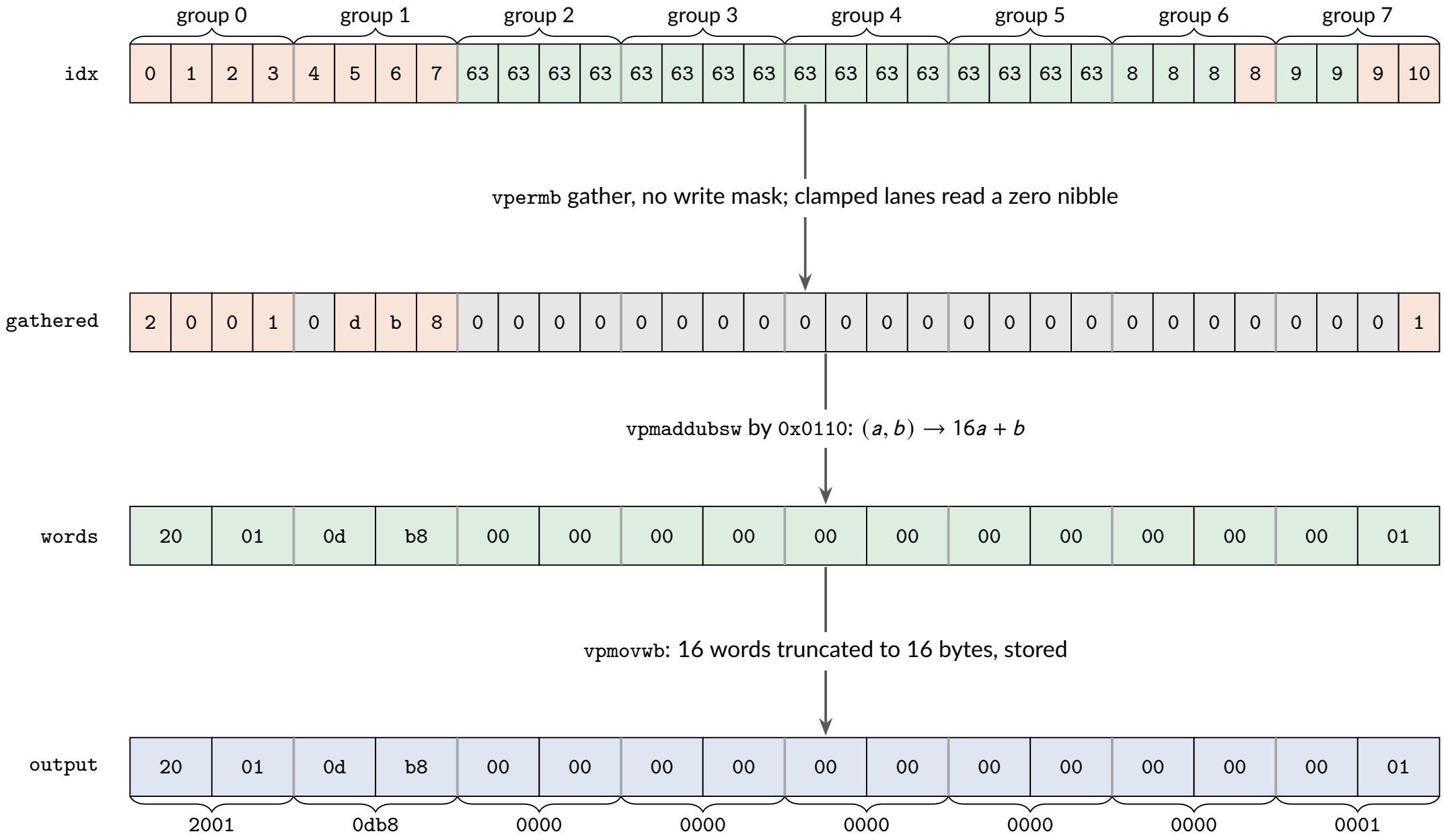}}
  \caption{The AVX-512 IPv6 kernel on \texttt{2001:db8::1} (second half of the processing). }%
  \label{fig:ipv6-gather}
\end{figure}

\paragraph{Gather and fold.}
Each output hextet is at most four nibbles and is right-aligned in its group, so
the four source bytes of group~$i$ are at $q_i-4,\dots,q_i-1$: one byte addition
of the replicated constant $[-4,-3,-2,-1]$ to the broadcast ends. A group of
fewer than four digits makes the leading indices point before its start. Rather
than mask those lanes off, we \emph{clamp} them---a signed byte
maximum against $q_{i-1}$, the colon that ends the previous group, which the
translation table maps to zero. A short group therefore reads zero
nibbles for its missing leading digits, and the gather stays a plain
\texttt{vpermb} with no write mask. Group~0 has no preceding colon; its clamp
target is $-1$, that is byte~\num{63}, which the colon-filled tail also makes a
zero (since $n \le \num{45}$, byte \num{63} is always tail). Removing the write
mask retires a vector compare, a \texttt{knot}, a \num{16}-bit mask constant, two
broadcasts, and---the largest item---a pair of mask-register widening moves that
the compiler places directly on the path to the gather. Finally one
\texttt{vpmaddubsw} against the replicated constant \texttt{0x0110} folds each
adjacent nibble pair $(a,b)$ into $16a+b$, and \texttt{vpmovwb} truncates the
sixteen resulting words to the sixteen output bytes and stores them in a single
instruction.
Figures~\ref{fig:ipv6-layout} and~\ref{fig:ipv6-gather} trace
\texttt{2001:db8::1} through the two halves of the parser.

\paragraph{The compressed form.}
Two adjacent colons, both inside the string, mark a \texttt{::}; the test is
three bitwise operations on $C$. The compressed offsets are then the boundaries
of the address's \emph{fields}: with $c$ colons inside the string there are
$c+1$ fields, and the \texttt{::} appears as a field of width zero. Let $h$ be
the number of fields before the \texttt{::}, a population count of the colons
below it (plus one when the \texttt{::} does not start the address). The groups
before the gap keep their place, and the groups after it are counted from the
end, so output slot~$j$ takes
\[
  \text{field } j \text{ if } j < h,\qquad
  \text{field } c-7+j \text{ if } c-7+j \ge h,\qquad
  \text{an inserted zero group otherwise.}
\]
This is one byte addition, two comparisons against $h$ and a blend to form the
sixteen field indices, and two \texttt{pshufb} under the same write mask to fetch
the ends and the clamp targets of the selected fields. The inserted groups take
$-1$ for both from the merge value of the masked shuffles, so all four of their
indices land on byte~\num{63} and they read as \texttt{0000}. A field of
width zero---the \texttt{::} itself, when it is selected---reads zeros as well.
The gather-and-fold tail then runs unchanged.

The colon-filled tail pays off again here: the compressed lanes past the last
real colon are contiguous tail-colon positions whose width is exactly zero, so
they pass the width test (which only rejects a group of more than four digits),
and the slot formula never selects them.

\paragraph{Validation.}
Every predicate stays in a mask register until the last moment. On the
uncompressed arm the address is valid when it holds exactly seven colons inside
$[0,n)$, when every group has one to four digits, and when no byte failed the
fused sign-bit scan. The width test subtracts two from the offset-by-one widths
and compares the result, as unsigned bytes, against a vector that holds \num{3}
in the eight group lanes and \num{255} in the others: more than four digits
exceeds \num{3}, a zero-width group underflows, and a lane that is not a group
cannot trip the compare. No general-register masking is needed. The
compressed arm adds tests on $C$---at most one \texttt{::}, no leading or
trailing colon outside the \texttt{::}, and at least one group elided: the $c$
colons, less one for a \texttt{::} at either end of the address, must delimit
at most seven groups. Since the \texttt{::} itself is a field of width zero,
its width test rejects only a group of more than four digits. The predicates are
combined with \texttt{kor} and cross to a general-purpose register once.

As an example, \texttt{2001:db8::1} has $n=\num{11}$ and colons at \num{4},
\num{8} and~\num{9}, with the tail supplying colons from \num{11} on. Compression
gives ends $(4,8,9,11,12,\dots)$ and widths $(4,3,0,1,0,\dots)$: there are
$c=3$ colons, and the zero-width field at index~\num{2} is the \texttt{::}, with
$h=2$ fields before it. Slots \num{0} and~\num{1} take fields \num{0}
and~\num{1}; slot~$j\ge 2$ takes field $j-4$ when that is at least two, so
slots \num{6} and~\num{7} take fields \num{2} and~\num{3}, and slots \num{2}
to~\num{5} are inserted. The eight slots receive ends
$(4,8,-,-,\allowbreak -,-,9,11)$ and clamp targets $(-1,4,-1,-1,\allowbreak
-1,-1,8,9)$. Group~\num{1}
reads bytes $4..7$, that is \texttt{`:'}, \texttt{`d'}, \texttt{`b'},
\texttt{`8'}, whose first character translates to zero and yields
\texttt{0x0db8}; group~\num{7} reads $9,9,9,10$ after clamping and yields
\texttt{0x0001}; group~\num{6} reads the colon at byte~\num{8} four times, and the
four inserted groups read byte~\num{63} four times: all yield zero.

\paragraph{Embedded IPv4.}
An IPv6 address may write its last \num{32} bits as a dotted quad
(RFC~4291~\cite{rfc4291}), and both SIMD arms reject that form on purpose: the
dot translates to \texttt{0x80} and trips the non-hexadecimal check. Re-walking
the entire string with a scalar parser would cost hundreds of cycles
(\texttt{inet\_pton} takes \numrange{310}{380}~cycles per address of the realistic
corpus, Table~\ref{tab:ipv6real}), an order of magnitude more than the uncompressed arm. Since
\texttt{X:$d$.$d$.$d$.$d$} denotes exactly the address \texttt{X:AABB:CCDD}, we
instead confirm that every dot follows the last colon and parse the quad with
the strict table-driven IPv4 kernel of Section~\ref{sec:simd-ipv4}. Then, in
the register that holds the address, we replace the quad by the characters
\texttt{0:0} followed by the colon fill: \texttt{X:0:0} has the group layout of
the address, and contains no dot. The same core parses it, and the four bytes of
the quad overwrite the last four bytes of the result. Nothing is copied to
memory: the IPv4 kernel reads the quad directly from the input string. When the
dots do not all follow the last colon, when the quad is not a strict dotted
quad, or when the rewritten address is rejected, the routine defers to the
scalar reference parser, which matches \texttt{inet\_pton}; a string with dots
but no colon is invalid. A string without a
dot that the core rejects is invalid, and the wrapper returns that verdict
directly: a second \texttt{::}, a zone identifier, an over-long group or a stray
character. This shortcut is sound only if the core never rejects a valid
dot-free address, which our verification checks against \texttt{inet\_pton}
(Section~\ref{sec:method}).

\section{Experiments}%
\label{sec:experiments}

We seek to examine the speed of the various parsing strategies on recent processors. For this purpose, we run a series of benchmarks written in C++, comparing different alternatives.

\subsection{Method}%
\label{sec:method}

We benchmark each parser on \num{\corpusSize} addresses, drawn from the
corpora of Section~\ref{sec:corpora}. Each timed pass parses every address
once, and we report the minimum time across passes to reduce noise.
To prevent the compiler from eliding the work, we consume one byte of each parsed
result. Using hardware performance counters~\cite{counters}, we measure CPU
cycles, retired instructions and mispredicted branches, and report throughput in
millions of addresses per second (Mv/s), cycles per address (c/a), instructions
per address (i/a), instructions per cycle (i/c), and branch misses per address
(b/a).

\paragraph{A new order on every pass.}
Processors predict the direction of each conditional branch from the history of
recent outcomes~\cite{seznec2006tage} and execute instructions along the
predicted path before the branch is resolved. A misprediction discards that
work and restarts the pipeline, which costs about 10 to 20~cycles on recent
processors~\cite{fog2025microarchitecture}.
A benchmark that parses the same addresses in the same order pass after pass
lets the branch predictor learn the sequence, and a parser that branches on the
shape of each address then appears to be free of branch mispredictions.
Table~\ref{tab:branchlearning} measures the effect on the Intel Xeon Gold 6548N
by timing each parser over corpora of \num{1000} to one million addresses,
visited either in a fixed order or in a new order on every pass. Our AVX-512
IPv4 parsers have no data-dependent branch, and the order makes no difference.
The \emph{SSE (Mu\l{}a)} parser ends with a short loop over the octets: in a
fixed order the predictor learns it entirely up to \num{5000}~addresses
(\num{0.03} misses per address, against \num{1.39} in a new order), and the
parser then appears to take \num{19.5}~cycles per address instead of
\num{65.5}. Our IPv6 parser, whose branches choose between the arms of
Section~\ref{sec:simd-ipv6}, mispredicts \num{0.05} times per address over
\num{20000} addresses in a fixed order, against \num{0.13} in a new order, and
the fixed order converges to the new one only around a few hundred thousand
addresses. The scalar parsers, with several data-dependent branches per
address, are learned only on the smallest corpora. Therefore,
before each timed pass, an untimed step shuffles the addresses and copies them,
in the new order, into one contiguous buffer that the pass then reads
sequentially; each pass of each parser sees a fresh, uniformly random order.
Table~\ref{tab:branchlearning} is produced by the
\texttt{branch\_learning} program of our benchmark suite.

\begin{table*}
  \centering
  \caption{Branch misses per address when the addresses are visited in the same order on every pass (fixed) and in a new random order on every pass (new), for corpora of 1000 to one million addresses drawn from the realistic corpora, on the Intel Xeon Gold 6548N. The table-free AVX-512 IPv4 parser behaves like the table-driven one.}%
  \label{tab:branchlearning}
  \begin{tabular}{lrrrrrrrrrr}
    \toprule
    & \multicolumn{2}{c}{1k} & \multicolumn{2}{c}{5k} & \multicolumn{2}{c}{20k} & \multicolumn{2}{c}{100k} & \multicolumn{2}{c}{1M} \\
    Parser & fixed & new & fixed & new & fixed & new & fixed & new & fixed & new \\ \midrule
    IPv4: AVX-512 (ours, table) & 0.00 & 0.00 & 0.00 & 0.00 & 0.00 & 0.00 & 0.00 & 0.00 & 0.00 & 0.00 \\
    IPv4: SSE (Mu\l{}a) & 0.00 & 1.36 & 0.03 & 1.39 & 1.27 & 1.40 & 1.39 & 1.40 & 1.41 & 1.41 \\
    IPv4: ada (scalar) & 0.65 & 1.83 & 1.81 & 1.91 & 1.93 & 1.93 & 1.87 & 1.87 & 1.92 & 1.87 \\
    IPv4: \texttt{inet\_pton} & 0.22 & 1.51 & 1.23 & 1.54 & 1.47 & 1.53 & 1.54 & 1.54 & 1.57 & 1.56 \\
    IPv6: AVX-512 (ours) & 0.00 & 0.14 & 0.00 & 0.13 & 0.05 & 0.13 & 0.12 & 0.13 & 0.13 & 0.13 \\
    IPv6: ada (scalar) & 2.56 & 5.14 & 6.13 & 6.53 & 6.58 & 6.68 & 6.78 & 6.77 & 6.77 & 6.77 \\
    IPv6: \texttt{inet\_pton} & 2.77 & 4.64 & 6.48 & 6.73 & 6.85 & 6.98 & 7.07 & 7.05 & 7.07 & 7.06 \\
    \bottomrule
  \end{tabular}
\end{table*}

We check the SIMD parsers against \texttt{inet\_pton} on every generated
address, and every parser against a curated suite of valid forms, of the
permissive IPv4 forms of Algorithm~\ref{alg:whatwg} and of malformed strings.
With every input placed against an unmapped memory page, so that a read past
the string would fault, both IPv4 kernels also agree with an independent
reference on all $2^{32}$ addresses and on about \num{780}~million adversarial
strings, and our IPv6 parser agrees with \texttt{inet\_pton} on two million
non-canonical renderings with random edits.

\subsection{Software}

The reference conversion routines are \texttt{inet\_pton} and
\texttt{inet\_aton} from POSIX, and \texttt{getaddrinfo}, which is
protocol-independent (we call it with the \texttt{AI\_NUMERICHOST} flag to
suppress name resolution).
The \texttt{getaddrinfo} function is the interface applications most often call in practice,
but it carries
extra overhead. We additionally benchmark three popular open-source libraries:
the pure-C \texttt{ipv6-parse}~\cite{jreppipv6}; the header-only C++
\texttt{ipaddress}~\cite{shaleevipaddress}; and Boost.Asio's
\texttt{make\_address} functions~\cite{boostasio}. 
We also use a scalar parser ported from the \texttt{ada} URL
library~\cite{adaurl,nizipli2024parsing}, which implements the WHATWG
algorithm~\cite{whatwgurl}.
For IPv4 it consumes up to four parts, decoding each as decimal, octal, or
hexadecimal, and packs the result. For IPv6 it walks the hextets, tracks the
\texttt{::} compression point, handles the embedded IPv4 tail, and shifts the
compressed groups into place. For IPv4 we also include the SSE parsers of
Mu\l{}a~\cite{mula2023ipv4} and \texttt{simdzone}~\cite{simdzone}. We compare
our kernels with the prior AVX-512 parsers of Adiga~\cite{adiga2026ipv4}
(IPv4 and IPv6) and Fors~\cite{fors2026ipv6} (IPv6) in
Section~\ref{sec:prior}.

\subsection{Corpora}%
\label{sec:corpora}

For IPv4 we draw uniform \num{32}-bit integers and render them with
\texttt{inet\_ntop}. Every strict dotted quad is then equally likely, and the
rendered lengths cover the whole \num{7}--\num{15}-byte range, so the corpus
exercises all \num{81} digit layouts of Section~\ref{sec:simd-ipv4}. About
three quarters of these addresses are \num{13} to \num{15}~characters long,
and they rarely repeat.

The IPv4 literals found in URLs look different: they are dominated by a few
short, repeated addresses and by private networks. Our second IPv4 corpus uses
the generator of the IPv4 benchmark of the ada library~\cite{adaurl}. It draws
\SI{20}{\percent} of its addresses as \texttt{127.0.0.1} and
\SI{3}{\percent} as other loopback addresses; \SI{6}{\percent} as
\texttt{0.0.0.0}; \SI{25}{\percent} on home networks (\texttt{192.168.1.1},
\texttt{192.168.0.1} and other \texttt{192.168.0.0/16} hosts);
\SI{12}{\percent} in \texttt{10.0.0.0/8} and \SI{4}{\percent} in
\texttt{172.16.0.0/12} (half of them on Docker's default bridge);
\SI{5}{\percent} among well-known public resolvers and the cloud metadata
endpoint \texttt{169.254.169.254}; and the remaining \SI{25}{\percent} as
public unicast addresses. As for IPv6, the weights are a model rather than a
measurement, and the generator uses a fixed seed. The result averages
\corpusRealFourChars~characters, and \corpusRealFourLenSeven\% of its
addresses have the minimal length of seven.

For IPv6 the same recipe---uniform \num{128}-bit values rendered with
\texttt{inet\_ntop}, which produces the RFC~5952 canonical form---is
\emph{not} representative, and it is worth being explicit about why. A uniform
\num{128}-bit value essentially never contains a run of zero hextets, so
\texttt{inet\_ntop} emits eight four-digit hextets: the corpus averages
\corpusRandSixChars~characters, none of its addresses contains
a \texttt{::}, and none embeds an IPv4 literal. It therefore measures a single
one of the three paths a SIMD IPv6 parser has---the uncompressed arm---and hides
the cost of the other two. We report it because it is the natural worst case for
length and because it is what prior work measures, but we pair it with a second
corpus.

The second corpus fixes the two things that determine an address's rendered
\emph{shape}: how many leading hextets are pinned by the prefix (hence where a
\texttt{::} can fall) and how much entropy the interface identifier carries. A
block is drawn from a weighted table of \num{19} prefixes: ten \texttt{/32}
global-unicast allocations, the size the regional registries commonly assign;
four longer assignments between \texttt{/40} and \texttt{/48}, which pin more
hextets and so render shorter; and the special-purpose prefixes any real capture
contains---link-local \texttt{fe80::/10}, unique-local \texttt{fd00::/8},
IPv4-mapped \texttt{::ffff:0:0/96}, documentation \texttt{2001:db8::/32}, and
NAT64 \texttt{64:ff9b::/96}~\cite{rfc6052}. The interface identifier is then drawn from one of
three styles: full entropy for \SI{40}{\percent} of addresses (privacy-extension
clients, which give long hextets and no \texttt{::}), a low or sequential host
number for another \SI{40}{\percent} (servers, gateways and resolvers, which give
short hextets and a long \texttt{::} run), and an EUI-64 derived from a MAC
address for the remaining \SI{20}{\percent} (\texttt{ff:fe} in the middle, the
universal/local bit flipped). Under the two \texttt{/96} prefixes the low
\num{32}~bits are a random IPv4 address, so those addresses render with dots.
Every address is rendered with \texttt{inet\_ntop}, exactly as in the random
corpus, so both corpora consist of RFC~5952 canonical strings; the generator uses
a fixed seed and is reproducible. The result averages
\corpusRealSixChars~characters, \corpusRealSixDC\% of addresses contain a
\texttt{::}, and \corpusRealSixVfour\% embed an IPv4 literal.

The weights are plausible shares of a capture rather than measurements, and this
corpus is an approximation to observed traffic, not a substitute for it: what it
reproduces faithfully is the distribution of textual \emph{shapes}, which is all
a parser sees. Our benchmark also accepts a file of observed addresses---such as
the TUM IPv6 Hitlist---for readers who wish to substitute their own.

\subsection{Systems}%
\label{sec:systems}

We ran our benchmarks on the five x86-64 systems of Table~\ref{tab:test-cpus},
all of which support AVX-512. Four are ephemeral bare-metal instances on Amazon
Web Services (AWS, \texttt{us-east-1}), spanning two recent Intel and two recent AMD
server generations; the fifth is a local dual-socket Intel server. Bare-metal
instances are required for direct access to the hardware performance-counter unit.
The AWS instances compile with GCC~14.3 and the local server with GCC~16.2,
always with the \texttt{-march=native} flag, which enables AVX-512. Retired-instruction counts for the parsers we compile
ourselves depend little on the machine: they agree to within about
\SI{20}{\percent}, the differences coming from \texttt{-march=native} (Intel and AMD
targets differ) and from the compiler version of the local server; the counts for \texttt{inet\_pton}, \texttt{inet\_aton} and
\texttt{getaddrinfo} differ by a few percent between the local server and the AWS
instances because their C libraries differ.

\begin{table}
  \caption{Systems used for benchmarking, with the clock frequency measured during the runs. All are x86-64 with AVX-512. The Xeon Gold 6548N is a local server; the others are ephemeral bare-metal AWS instances (\texttt{us-east-1}).}%
  \label{tab:test-cpus}
  \centering
  \begin{tabular}{lccc}\toprule
    Processor & Frequency & Microarchitecture & Compiler \\
    \midrule
    Intel Xeon Gold 6548N & \SI{3.5}{\GHz} & Emerald Rapids (x86-64, 2024) & GCC 16 \\
    Intel Xeon 6975P-C & \SI{3.9}{\GHz} & Granite Rapids (x86-64, 2025) & GCC 14 \\
    Intel Xeon Platinum 8488C & \SI{3.8}{\GHz} & Sapphire Rapids (x86-64, 2023) & GCC 14 \\
    AMD EPYC 9R45 & \SI{4.5}{\GHz} & Zen 5 / Turin (x86-64, 2024) & GCC 14 \\
    AMD EPYC 9R14 & \SI{3.7}{\GHz} & Zen 4 / Genoa (x86-64, 2023) & GCC 14 \\
    \bottomrule
  \end{tabular}\restartrowcolors
\end{table}

\subsection{Throughput}%
\label{sec:results}

\begin{figure}
  \centering
  \includegraphics[width=\linewidth]{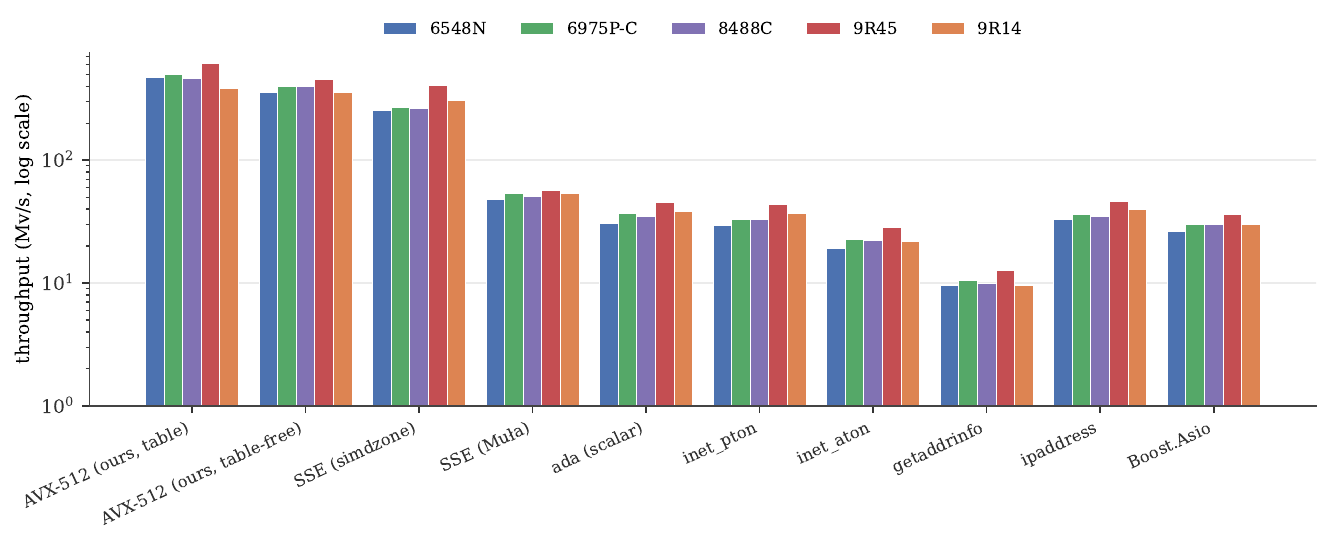}
  \caption{IPv4 parsing throughput (millions of addresses per second, log
  scale). Higher is better. Colours identify the machine and are consistent
  across all figures.}%
  \label{fig:ipv4}
\end{figure}

\begin{figure}
  \centering
  \includegraphics[width=\linewidth]{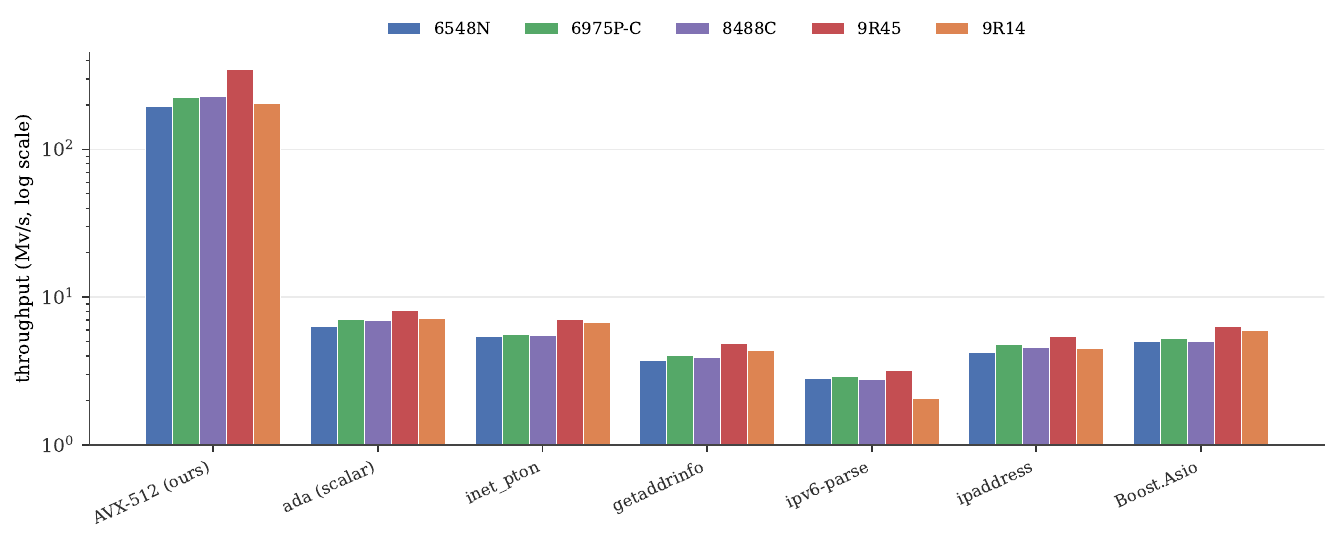}
  \caption{IPv6 parsing throughput on the random corpus (millions of addresses
  per second, log scale). Higher is better.}%
  \label{fig:ipv6}
\end{figure}

\begin{figure}
  \centering
  \includegraphics[width=\linewidth]{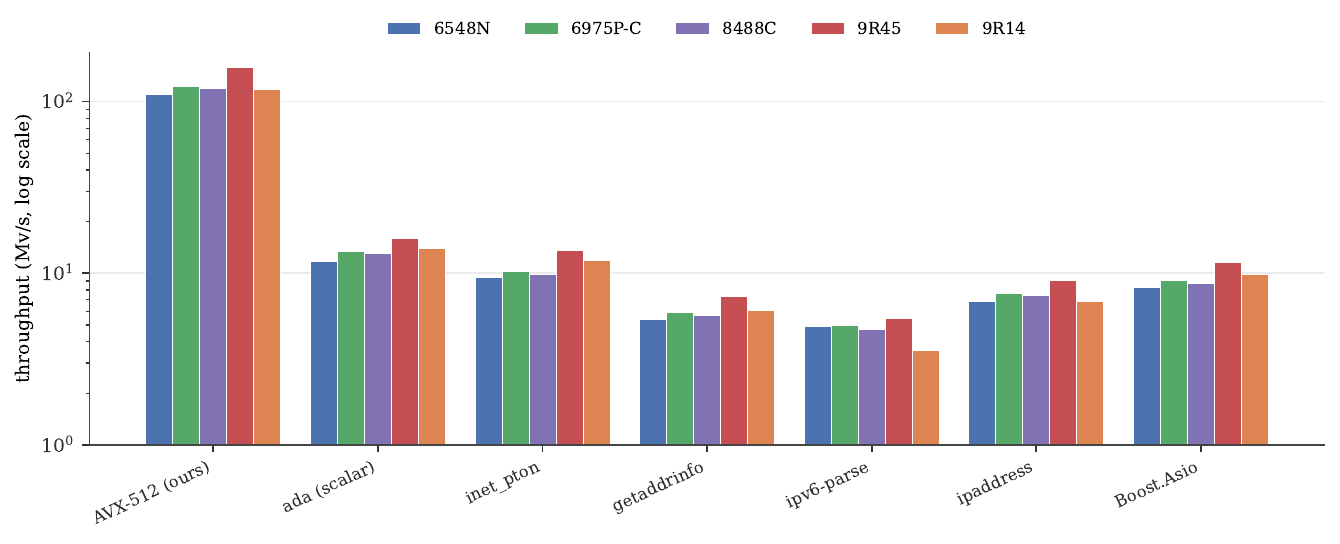}
  \caption{IPv6 parsing throughput on the realistic corpus (log scale). Compared with
  Figure~\ref{fig:ipv6}, the scalar parsers gain from the shorter strings while
  the SIMD parser pays for the \texttt{::} and embedded-IPv4 forms that the
  random corpus never produces.}%
  \label{fig:ipv6real}
\end{figure}

Tables~\ref{tab:ipv4}, \ref{tab:ipv4real}, \ref{tab:ipv6}
and~\ref{tab:ipv6real} report throughput, and cycles, instructions and branch
misses per address, for every parser on every machine---for IPv4 and for IPv6,
on each of their two corpora (Section~\ref{sec:corpora}). Figures~\ref{fig:ipv4}, \ref{fig:ipv6}
and~\ref{fig:ipv6real} show the throughput graphically.

\begin{table*}
  \centering
  \caption{IPv4 parsing, \emph{random} corpus: throughput (millions of addresses per second, Mv/s), cycles (c/a), instructions (i/a) and branch misses (b/a) per address over \num{\corpusSize} random addresses, visited in a new random order on every pass. Higher Mv/s is better.}%
  \label{tab:ipv4}
  \setlength{\tabcolsep}{4pt}
  \resizebox{\textwidth}{!}{%
  \begin{tabular}{lcccccccccccccccccccc}
    \toprule
    \multicolumn{1}{c}{Method} & \multicolumn{4}{c}{6548N} & \multicolumn{4}{c}{6975P-C} & \multicolumn{4}{c}{8488C} & \multicolumn{4}{c}{9R45} & \multicolumn{4}{c}{9R14} \\
    & {Mv/s} & {c/a} & {i/a} & {b/a} & {Mv/s} & {c/a} & {i/a} & {b/a} & {Mv/s} & {c/a} & {i/a} & {b/a} & {Mv/s} & {c/a} & {i/a} & {b/a} & {Mv/s} & {c/a} & {i/a} & {b/a} \\ \midrule
    AVX-512 (ours, table) & 469 & 7.5 & 38 & 0.00 & 496 & 7.9 & 41 & 0.00 & 466 & 8.2 & 41 & 0.00 & 608 & 7.5 & 41 & 0.00 & 387 & 9.6 & 41 & 0.00 \\
    AVX-512 (ours, table-free) & 355 & 9.9 & 43 & 0.00 & 399 & 9.8 & 44 & 0.00 & 395 & 9.6 & 44 & 0.00 & 454 & 10.0 & 44 & 0.00 & 357 & 10.4 & 44 & 0.00 \\
    SSE (simdzone) & 256 & 13.7 & 52 & 0.00 & 267 & 14.6 & 54 & 0.00 & 263 & 14.5 & 54 & 0.00 & 406 & 11.2 & 57 & 0.00 & 309 & 12.0 & 57 & 0.00 \\
    SSE (Mu\l{}a) & 48 & 73.0 & 116 & 1.63 & 53 & 73.1 & 129 & 1.63 & 51 & 75.0 & 129 & 1.62 & 57 & 79.1 & 128 & 1.67 & 54 & 68.6 & 128 & 1.76 \\
    ada (scalar) & 30 & 115 & 302 & 1.80 & 37 & 107 & 304 & 1.90 & 35 & 109 & 304 & 1.86 & 46 & 99.1 & 304 & 1.71 & 38 & 97.3 & 304 & 1.72 \\
    \texttt{inet\_pton} & 30 & 118 & 339 & 1.75 & 33 & 118 & 333 & 1.86 & 33 & 116 & 333 & 1.75 & 43 & 104 & 334 & 1.74 & 37 & 100 & 335 & 1.73 \\
    \texttt{inet\_aton} & 19 & 182 & 746 & 1.81 & 22 & 173 & 749 & 1.83 & 22 & 172 & 750 & 1.84 & 28 & 159 & 750 & 1.71 & 22 & 169 & 750 & 1.71 \\
    \texttt{getaddrinfo} & 9.5 & 366 & 1610 & 1.83 & 10 & 374 & 1610 & 1.84 & 10.0 & 381 & 1610 & 1.83 & 13 & 357 & 1610 & 1.65 & 9.6 & 384 & 1610 & 1.73 \\
    ipaddress & 33 & 106 & 304 & 1.90 & 36 & 108 & 296 & 1.95 & 35 & 108 & 297 & 1.94 & 46 & 97.5 & 303 & 1.73 & 40 & 93.2 & 303 & 1.74 \\
    Boost.Asio & 26 & 133 & 389 & 1.79 & 30 & 129 & 388 & 1.83 & 30 & 127 & 388 & 1.78 & 36 & 124 & 394 & 1.72 & 30 & 124 & 394 & 1.73 \\
    \bottomrule
  \end{tabular}}
\end{table*}

\begin{table*}
  \centering
  \caption{IPv4 parsing, \emph{realistic} corpus: throughput (Mv/s), cycles (c/a), instructions (i/a) and branch misses (b/a) per address over \num{\corpusSize} addresses drawn from the mix of Section~\ref{sec:corpora}, visited in a new random order on every pass. Higher Mv/s is better.}%
  \label{tab:ipv4real}
  \setlength{\tabcolsep}{4pt}
  \resizebox{\textwidth}{!}{%
  \begin{tabular}{lcccccccccccccccccccc}
    \toprule
    \multicolumn{1}{c}{Method} & \multicolumn{4}{c}{6548N} & \multicolumn{4}{c}{6975P-C} & \multicolumn{4}{c}{8488C} & \multicolumn{4}{c}{9R45} & \multicolumn{4}{c}{9R14} \\
    & {Mv/s} & {c/a} & {i/a} & {b/a} & {Mv/s} & {c/a} & {i/a} & {b/a} & {Mv/s} & {c/a} & {i/a} & {b/a} & {Mv/s} & {c/a} & {i/a} & {b/a} & {Mv/s} & {c/a} & {i/a} & {b/a} \\ \midrule
    AVX-512 (ours, table) & 467 & 7.5 & 38 & 0.00 & 496 & 7.9 & 41 & 0.00 & 466 & 8.2 & 41 & 0.00 & 609 & 7.4 & 41 & 0.00 & 386 & 9.6 & 41 & 0.00 \\
    AVX-512 (ours, table-free) & 355 & 9.8 & 43 & 0.00 & 401 & 9.8 & 44 & 0.00 & 395 & 9.6 & 44 & 0.00 & 455 & 9.9 & 44 & 0.00 & 357 & 10.4 & 44 & 0.00 \\
    SSE (simdzone) & 256 & 13.7 & 52 & 0.00 & 268 & 14.6 & 54 & 0.00 & 263 & 14.5 & 54 & 0.00 & 406 & 11.2 & 57 & 0.00 & 309 & 12.0 & 57 & 0.00 \\
    SSE (Mu\l{}a) & 54 & 64.1 & 110 & 1.39 & 60 & 65.0 & 123 & 1.39 & 57 & 66.6 & 123 & 1.40 & 63 & 71.7 & 122 & 1.39 & 60 & 61.4 & 122 & 1.49 \\
    ada (scalar) & 31 & 114 & 285 & 1.70 & 37 & 105 & 283 & 1.87 & 36 & 105 & 283 & 1.78 & 49 & 92.2 & 283 & 1.63 & 40 & 92.9 & 283 & 1.65 \\
    \texttt{inet\_pton} & 34 & 103 & 297 & 1.58 & 37 & 105 & 291 & 1.61 & 37 & 103 & 291 & 1.56 & 48 & 94.7 & 292 & 1.53 & 41 & 89.2 & 292 & 1.55 \\
    \texttt{inet\_aton} & 20 & 175 & 705 & 1.75 & 24 & 162 & 708 & 1.71 & 24 & 161 & 708 & 1.73 & 30 & 152 & 708 & 1.64 & 23 & 163 & 708 & 1.66 \\
    \texttt{getaddrinfo} & 9.6 & 361 & 1570 & 1.76 & 11 & 369 & 1570 & 1.76 & 10 & 370 & 1570 & 1.73 & 13 & 352 & 1570 & 1.60 & 9.8 & 376 & 1570 & 1.69 \\
    ipaddress & 35 & 99.2 & 260 & 1.92 & 39 & 98.9 & 253 & 2.04 & 38 & 99.5 & 253 & 1.99 & 51 & 88.9 & 259 & 1.71 & 44 & 83.2 & 259 & 1.75 \\
    Boost.Asio & 29 & 120 & 346 & 1.60 & 34 & 116 & 345 & 1.64 & 33 & 114 & 345 & 1.55 & 41 & 111 & 352 & 1.51 & 33 & 112 & 352 & 1.54 \\
    \bottomrule
  \end{tabular}}
\end{table*}

\begin{table*}
  \centering
  \caption{IPv6 parsing, \emph{random} corpus: throughput (Mv/s), cycles (c/a), instructions (i/a) and branch misses (b/a) per address over \num{\corpusSize} addresses rendered from uniform \num{128}-bit values, visited in a new random order on every pass. Higher Mv/s is better.}%
  \label{tab:ipv6}
  \setlength{\tabcolsep}{4pt}
  \resizebox{\textwidth}{!}{%
  \begin{tabular}{lcccccccccccccccccccc}
    \toprule
    \multicolumn{1}{c}{Method} & \multicolumn{4}{c}{6548N} & \multicolumn{4}{c}{6975P-C} & \multicolumn{4}{c}{8488C} & \multicolumn{4}{c}{9R45} & \multicolumn{4}{c}{9R14} \\
    & {Mv/s} & {c/a} & {i/a} & {b/a} & {Mv/s} & {c/a} & {i/a} & {b/a} & {Mv/s} & {c/a} & {i/a} & {b/a} & {Mv/s} & {c/a} & {i/a} & {b/a} & {Mv/s} & {c/a} & {i/a} & {b/a} \\ \midrule
    AVX-512 (ours) & 195 & 17.9 & 67 & 0.00 & 225 & 17.3 & 60 & 0.00 & 230 & 16.6 & 60 & 0.00 & 349 & 13.0 & 58 & 0.00 & 206 & 18.0 & 58 & 0.00 \\
    ada (scalar) & 6.3 & 550 & 819 & 15 & 7.1 & 549 & 808 & 15 & 6.9 & 546 & 808 & 14 & 8.1 & 560 & 808 & 14 & 7.2 & 510 & 808 & 16 \\
    \texttt{inet\_pton} & 5.5 & 639 & 925 & 15 & 5.6 & 692 & 866 & 18 & 5.5 & 685 & 866 & 18 & 7.1 & 637 & 867 & 15 & 6.7 & 549 & 867 & 16 \\
    \texttt{getaddrinfo} & 3.7 & 939 & 2220 & 15 & 4.0 & 970 & 2100 & 18 & 3.9 & 974 & 2100 & 18 & 4.9 & 924 & 2080 & 15 & 4.4 & 839 & 2080 & 15 \\
    ipv6-parse & 2.8 & 1230 & 3470 & 15 & 2.9 & 1340 & 3840 & 15 & 2.8 & 1380 & 3840 & 15 & 3.2 & 1420 & 3840 & 18 & 2.1 & 1780 & 3840 & 29 \\
    ipaddress & 4.2 & 829 & 2240 & 17 & 4.8 & 814 & 2290 & 16 & 4.6 & 830 & 2290 & 16 & 5.5 & 830 & 1900 & 16 & 4.5 & 814 & 1900 & 16 \\
    Boost.Asio & 5.0 & 701 & 1180 & 15 & 5.2 & 745 & 1150 & 18 & 5.0 & 756 & 1150 & 18 & 6.3 & 713 & 1160 & 15 & 6.0 & 617 & 1160 & 15 \\
    \bottomrule
  \end{tabular}}
\end{table*}

\begin{table*}
  \centering
  \caption{IPv6 parsing, \emph{realistic} corpus: throughput (Mv/s), cycles (c/a), instructions (i/a) and branch misses (b/a) per address over \num{\corpusSize} addresses whose textual shapes follow those of real traffic (Section~\ref{sec:corpora}), visited in a new random order on every pass. Higher Mv/s is better.}%
  \label{tab:ipv6real}
  \setlength{\tabcolsep}{4pt}
  \resizebox{\textwidth}{!}{%
  \begin{tabular}{lcccccccccccccccccccc}
    \toprule
    \multicolumn{1}{c}{Method} & \multicolumn{4}{c}{6548N} & \multicolumn{4}{c}{6975P-C} & \multicolumn{4}{c}{8488C} & \multicolumn{4}{c}{9R45} & \multicolumn{4}{c}{9R14} \\
    & {Mv/s} & {c/a} & {i/a} & {b/a} & {Mv/s} & {c/a} & {i/a} & {b/a} & {Mv/s} & {c/a} & {i/a} & {b/a} & {Mv/s} & {c/a} & {i/a} & {b/a} & {Mv/s} & {c/a} & {i/a} & {b/a} \\ \midrule
    AVX-512 (ours) & 110 & 31.8 & 112 & 0.13 & 123 & 31.9 & 103 & 0.13 & 120 & 31.7 & 103 & 0.13 & 159 & 28.4 & 103 & 0.13 & 117 & 31.6 & 103 & 0.14 \\
    ada (scalar) & 12 & 296 & 521 & 7.14 & 13 & 291 & 522 & 6.83 & 13 & 291 & 522 & 6.74 & 16 & 281 & 522 & 6.55 & 14 & 265 & 522 & 7.00 \\
    \texttt{inet\_pton} & 9.5 & 367 & 648 & 7.04 & 10 & 382 & 609 & 8.19 & 9.9 & 383 & 609 & 8.14 & 14 & 332 & 610 & 6.81 & 12 & 312 & 610 & 6.81 \\
    \texttt{getaddrinfo} & 5.3 & 653 & 1930 & 7.39 & 5.9 & 663 & 1820 & 8.52 & 5.7 & 666 & 1820 & 8.66 & 7.3 & 618 & 1820 & 7.24 & 6.1 & 603 & 1820 & 7.11 \\
    ipv6-parse & 4.9 & 711 & 2190 & 7.41 & 4.9 & 789 & 2440 & 7.36 & 4.7 & 808 & 2440 & 7.39 & 5.4 & 834 & 2440 & 8.79 & 3.5 & 1040 & 2440 & 13 \\
    ipaddress & 6.8 & 512 & 1450 & 7.14 & 7.6 & 511 & 1490 & 7.30 & 7.4 & 513 & 1490 & 6.94 & 9.1 & 499 & 1260 & 7.04 & 6.8 & 539 & 1260 & 7.38 \\
    Boost.Asio & 8.3 & 421 & 847 & 7.04 & 9.1 & 431 & 837 & 8.19 & 8.7 & 438 & 837 & 8.10 & 12 & 392 & 839 & 6.96 & 9.8 & 374 & 839 & 7.12 \\
    \bottomrule
  \end{tabular}}
\end{table*}

For IPv4, our table-driven AVX-512 parser is the fastest on every machine, at
\SIrange{387}{608}{\Mvs}, that is \numrange{7.5}{9.6}~cycles per address. The
fastest prior parser, the branchless \texttt{simdzone} SSE parser, reaches
\SIrange{256}{406}{\Mvs}: ours is \numrange{1.25}{1.9} times faster, while
reading no bytes past the address (Section~\ref{sec:simd-ipv4}). Ours is
\numrange{10}{16} times faster than \texttt{inet\_pton}, which manages
\SIrange{30}{43}{\Mvs}, and \numrange{40}{49} times faster than
\texttt{getaddrinfo}. The branchy \emph{SSE (Mu\l{}a)} variant, by contrast,
reaches only \SIrange{48}{57}{\Mvs}---faster than the scalar parsers but far
behind the branch-free SIMD parsers, for reasons we examine in
Section~\ref{sec:counters}. Among the scalar options, the \texttt{ada}-derived
reference parser is competitive with \texttt{inet\_pton}, but every scalar
parser is far behind the SIMD path. The realistic IPv4 corpus
(Table~\ref{tab:ipv4real}) changes nothing for the branch-free SIMD parsers,
whose times are within \SI{1}{\percent} of those on the random corpus; the
scalar parsers gain a little from the shorter strings.

\paragraph{Table-driven versus table-free.}
The table-free variant reaches \SIrange{355}{454}{\Mvs}
(\numrange{9.6}{10.4}~cycles per address), which is still \numrange{1.1}{1.5}
times faster than \texttt{simdzone}. It retires \numrange{43}{44} instructions
per address against \numrange{38}{41} for the table-driven parser, and costs
\numrange{0.8}{2.5}~cycles more, that is \SIrange{8}{25}{\percent} of
throughput: least on the Zen~4 processor and most on Zen~5 and on the Emerald
Rapids processor. The table-driven parser is thus the better choice when its
tables stay in cache; Section~\ref{sec:counters} examines the other case.

The gains are larger for IPv6, where scalar parsing is more branch-heavy, but
they depend strongly on the corpus. On the random corpus \texttt{inet\_pton}
manages only \SIrange{5}{7}{\Mvs}, while our AVX-512 parser reaches
\SIrange{195}{349}{\Mvs}---a factor of \numrange{30}{49}, and \numrange{47}{71}
against \texttt{getaddrinfo}.

The realistic corpus tells a different and, we believe, more useful story. Its
strings are shorter (\corpusRealSixChars\ characters on average against
\corpusRandSixChars), which helps every parser that walks them: \texttt{inet\_pton}
almost doubles, to \SIrange{9.5}{14}{\Mvs}. But
\corpusRealSixDC\% of its addresses contain a \texttt{::} and
\corpusRealSixVfour\% embed an IPv4 literal, and those two forms are precisely
the ones a SIMD parser handles least cheaply, so ours falls to
\SIrange{110}{159}{\Mvs} (\numrange{28}{32}~cycles per address). The advantage
over \texttt{inet\_pton} accordingly narrows from \numrange{30}{49} to
\numrange{9.9}{12}, and over \texttt{getaddrinfo} from \numrange{47}{71} to
\numrange{19}{22}. We regard the latter figures as the ones to quote: an order of
magnitude on input that looks like network traffic is a more honest claim than
a factor of forty on input no network carries.

\subsection{Comparison with the Prior AVX-512 Parsers}%
\label{sec:prior}

Table~\ref{tab:prior} measures our kernels against the AVX-512 parsers of
Adiga~\cite{adiga2026ipv4} (IPv4 and IPv6) and Fors~\cite{fors2026ipv6} (IPv6)
on the Intel Xeon Gold 6548N, with the corpora, timing loop and settings of
Section~\ref{sec:method}. Adiga's code was shared with us privately and has not
been published by its author as we write. All parsers agree with
\texttt{inet\_pton} on every address of every corpus. For IPv4, our
table-driven parser is \num{2.3} times faster than Adiga's and our table-free
parser \num{1.8} times, on both corpora. For IPv6, ours is \num{1.1} times
faster than Fors's and \num{1.4} times faster than Adiga's on the random corpus;
on the realistic corpus it is \num{1.6} times faster than Fors's and \num{1.2}
times faster than Adiga's. For IPv6, the instruction counts account for much
of these differences: on the random corpus, our IPv6 parser retires \num{67}
instructions per address, against \num{80} for Fors's and \num{83} for
Adiga's. On the realistic corpus, Fors's parser falls further behind, in part
because it reparses an embedded IPv4 quad with scalar code, whereas Adiga's
parser and ours both keep that case in vector registers
(Section~\ref{sec:related}).

\begin{table}
  \centering
  \caption{Our AVX-512 kernels against the prior AVX-512 parsers on the Intel Xeon Gold 6548N: throughput (Mv/s), cycles (c/a), instructions (i/a) and branch misses (b/a) per address over \num{\corpusSize} addresses of each corpus of Section~\ref{sec:corpora}, visited in a new random order on every pass. Our rows repeat the 6548N columns of Tables~\ref{tab:ipv4}, \ref{tab:ipv4real}, \ref{tab:ipv6} and~\ref{tab:ipv6real}.}%
  \label{tab:prior}
  \begin{tabular}{lcccc}
    \toprule
    Parser & Mv/s & c/a & i/a & b/a \\
    \midrule
    \multicolumn{5}{l}{IPv4, random} \\
    Adiga~\cite{adiga2026ipv4} & 200 & 17.5 & 57 & 0.00 \\
    ours, table-driven & 469 & 7.5 & 38 & 0.00 \\
    ours, table-free & 355 & 9.9 & 43 & 0.00 \\
    \midrule
    \multicolumn{5}{l}{IPv4, realistic} \\
    Adiga~\cite{adiga2026ipv4} & 200 & 17.5 & 57 & 0.00 \\
    ours, table-driven & 467 & 7.5 & 38 & 0.00 \\
    ours, table-free & 355 & 9.8 & 43 & 0.00 \\
    \midrule
    \multicolumn{5}{l}{IPv6, random} \\
    Adiga~\cite{adiga2026ipv4} & 143 & 24.4 & 83 & 0.00 \\
    Fors~\cite{fors2026ipv6} & 178 & 19.7 & 80 & 0.00 \\
    ours & 195 & 17.9 & 67 & 0.00 \\
    \midrule
    \multicolumn{5}{l}{IPv6, realistic} \\
    Adiga~\cite{adiga2026ipv4} & 90 & 39.0 & 117 & 0.13 \\
    Fors~\cite{fors2026ipv6} & 67 & 52.0 & 157 & 0.23 \\
    ours & 110 & 31.8 & 112 & 0.13 \\
    \bottomrule
  \end{tabular}
\end{table}

\subsection{Performance-Counter Analysis}%
\label{sec:counters}

Throughput alone conflates the algorithm with the clock speed and
microarchitecture of each machine. The instruction and cycle counters let us
separate the two and explain \emph{why} SIMD wins.

\begin{figure}
  \centering
  \includegraphics[width=\linewidth]{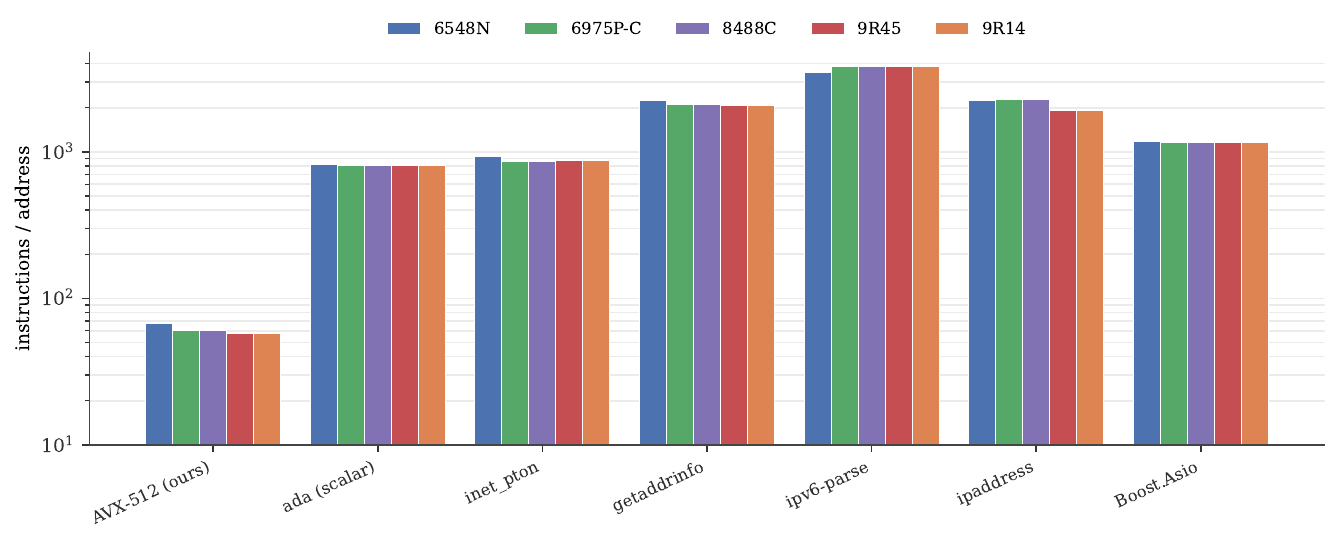}
  \caption{IPv6 parsing: retired instructions per address (log scale). The SIMD
  parser sits an order of magnitude below every scalar method, and the count is
  nearly independent of the machine---evidence that it reflects the algorithm,
  not the hardware.}%
  \label{fig:instr}
\end{figure}

\paragraph{Instruction counts.}
Figure~\ref{fig:instr} plots retired instructions per address on a logarithmic
scale. The SIMD parsers occupy a band an order of magnitude below every scalar
parser, and the gap is remarkably stable across machines---as it should be, since
retired-instruction count is largely a property of the algorithm and compiler,
not the hardware. For IPv4, our table-driven parser retires \numrange{38}{41}
instructions per address and \texttt{simdzone} \numrange{52}{57}, versus
roughly \num{335} for \texttt{inet\_pton} (an eightfold reduction) and about
\num{1610} for \texttt{getaddrinfo} (a $40\times$ reduction). For IPv6 the
contrast is sharper still: on the random corpus our AVX-512 parser retires
\numrange{58}{67} instructions per address, against \numrange{866}{925} for
\texttt{inet\_pton} ($14$--$15\times$), \numrange{2080}{2220} for
\texttt{getaddrinfo} ($33$--$36\times$), and \numrange{3470}{3840} for the
\texttt{ipv6-parse} library ($52$--$66\times$). The realistic corpus moves both
sides towards each other: the scalar counts fall, since their work is
proportional to the string length (\texttt{inet\_pton} to \numrange{609}{648}),
while ours rises to \numrange{103}{112}, because most addresses now take the
\texttt{::} path and one in twenty carries an embedded IPv4 quad. The reduction
is then sixfold against \texttt{inet\_pton} and \numrange{20}{24}-fold against
\texttt{ipv6-parse}---smaller, but still the same phenomenon. Parsing an entire
address with a fixed, branch-free sequence of vector operations does far
less work than a per-character loop.

\begin{figure}
  \centering
  \includegraphics[width=\linewidth]{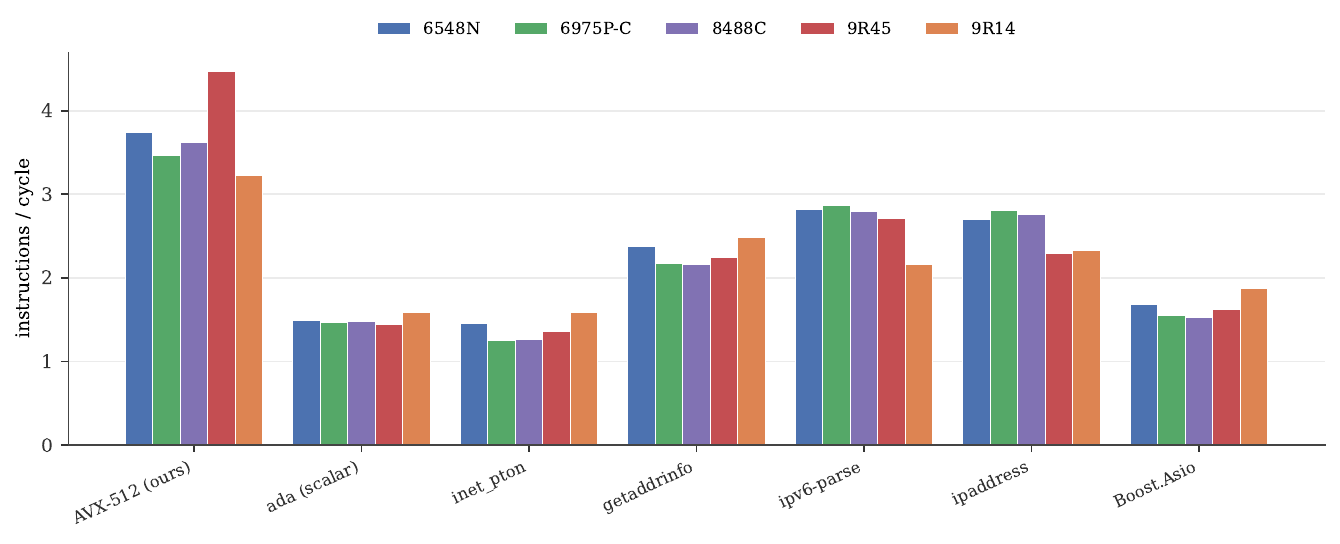}
  \caption{IPv6 parsing: instructions per cycle. The SIMD parser not only retires
  fewer instructions (Figure~\ref{fig:instr}) but also executes them with higher
  instruction-level parallelism than the branch-heavy scalar parsers.}%
  \label{fig:ipc}
\end{figure}

\paragraph{Instructions per cycle.}
A lower instruction count would not help if those instructions stalled. In fact
the SIMD parsers also sustain high instruction-level parallelism.
Figure~\ref{fig:ipc} shows instructions per cycle (IPC): the AVX-512 IPv6 parser
runs at \numrange{3.2}{4.5}~i/c on the random corpus and \numrange{3.2}{3.6} on
the realistic one, well above the \numrange{1.3}{2.0}~i/c of
\texttt{inet\_pton}. The two effects compound: the SIMD path retires an order
of magnitude fewer instructions \emph{and} executes each at about twice the
rate, yielding the observed cycle-count advantage: \numrange{13}{18}~cycles per
address for AVX-512 IPv6 on the random corpus and \numrange{28}{32} on the
realistic one, against \numrange{549}{692} and \numrange{312}{383} for
\texttt{inet\_pton}.

\paragraph{Effect of branches.}
The branch-miss columns make the role of branches explicit. On IPv4, our two
AVX-512 parsers and \texttt{simdzone} mispredict no branch at all, on either
corpus: they place the digits with a shuffle and express every validity check
as a vector mask. The \emph{SSE (Mu\l{}a)} variant instead finishes with a short
scalar loop over the octets, which mispredicts \numrange{1.4}{1.8} times per
address; despite the same SIMD front end it retires about three times as many
instructions as ours, at an IPC below~\num{2}, and on the random corpus it is
\numrange{7}{11} times slower than our table-driven parser and \numrange{5}{7}
times slower than \texttt{simdzone}. The scalar IPv4 parsers mispredict
\numrange{1.5}{2.1}
times per address. On IPv6, \texttt{inet\_pton} mispredicts \numrange{15}{18}
times per address on the random corpus and \numrange{6.8}{8.2} times on the
realistic one. Our IPv6 parser mispredicts no branch on the random corpus and
\numrange{0.13}{0.14} times per address on the realistic one, where the choice between the
clean arm, the \texttt{::} arm and the embedded-IPv4 path depends on the
address. With a fixed order, the processors would have learned most of these
branches (Section~\ref{sec:method}).

\paragraph{Cost of the table under cache pressure.}
Tables~\ref{tab:ipv4}--\ref{tab:ipv6real} parse \num{\corpusSize} addresses back to back, so the
\num{2.5}~kB of tables of the table-driven parser stay in the first-level
cache, and it is never charged for fetching them. That is the right measurement
for a DNS zone loader and the wrong one for a URL parser, which reaches the IPv4
routine only when a host is an IP literal and runs much unrelated code in
between. To put a number on the difference, we precede every parse with a sweep
that reads one byte per cache line of a buffer of \SI{64}{\kilo\byte} or
\SI{256}{\kilo\byte}. The sweep evicts the parser's data---its tables and its
vector constants---from the first-level cache, though not from the second, and
we compare the \emph{total} cost of one iteration, sweep plus parse, with that
of the same loop around a parser that only touches its input, so that no small
difference of large numbers is involved. Across the five machines, a parse then
costs \numrange{41}{71} extra cycles with the table-driven parser and
\numrange{5}{35} with the table-free one, on either corpus. The ordering of
Table~\ref{tab:ipv4} is reversed: the table-driven parser wins by
\numrange{0.8}{2.5}~cycles when its tables are resident and loses by
\numrange{29}{44} when they are not. It loses this much because its two table
loads are dependent: the select byte names the pattern, so the two misses are
paid one after the other.

To separate the cost of the table from that of the constants, we also flush
exactly the cache lines of each with \texttt{clflushopt} before every parse, so
that they come from memory. Flushing the vector constants alone costs either
parser \numrange{140}{970}~cycles, depending on the machine; flushing the
table as well costs the table-driven parser another \numrange{500}{540}~cycles
on four machines with the random corpus (\numrange{420}{1110} with the realistic
one, whose runs varied more), and about \num{1670} on the Zen~4 processor with
either corpus.

Crucially, both of our IPv4 parsers achieve their speed \emph{without} the
buffer over-read: their masked load reads exactly \texttt{len} bytes, whereas
\texttt{simdzone} and \emph{SSE (Mu\l{}a)} unconditionally read \num{16}
(Section~\ref{sec:simd-ipv4}). On AVX-512 hardware, the table-driven parser is
therefore the best choice for a program that parses addresses continuously, and
the table-free parser---still faster than \texttt{simdzone} on every
machine---for one that parses them occasionally.

\subsection{Impact in Node.js}%
\label{sec:node}

The table-free IPv4 kernel and the IPv6 kernel of
Section~\ref{sec:algorithms} ship in the \texttt{ada} URL
parser~\cite{adaurl,nizipli2024parsing}, which Node.js uses for its WHATWG
\texttt{URL} class. (\texttt{ada} ships the table-free kernel rather than the
table-driven one for the reason given in Section~\ref{sec:counters}: a URL
parser meets an IP literal only occasionally. For the same reason, its IPv6
parser hands an embedded quad to the table-free kernel, not to the table-driven
one as in Section~\ref{sec:simd-ipv6}.) An IP address is a small part of a URL, and a JavaScript
runtime does much more with a URL than parse its host, so it is fair to ask how
much of a tenfold gain on the address survives at that level. We measured it
directly. Starting from the Node.js main branch (commit \texttt{6e85052f}), we
replaced the vendored ada with ada including the kernels (commit
\texttt{fe189e52}) and built
two binaries that differ only in how \texttt{deps/ada} is compiled: for
baseline x86-64, like the rest of Node.js and the binaries that nodejs.org
distributes, or with \texttt{-march=x86-64-v4} plus VBMI, VBMI2 and VNNI, which
enables the kernels. Everything else, including the V8 engine, is the same.
Each binary runs the same script, which
times \texttt{new URL(s)} and \texttt{URL.canParse(s)} over \num{100000} URLs
of the form \texttt{http://\emph{h}/} whose host \emph{h} is drawn from each
corpus of Section~\ref{sec:corpora}. We report the best of five interleaved
trials on the Intel Xeon Gold 6548N, pinned to one core; the medians agree to
within \SI{4}{\percent}.

\begin{figure}
  \centering
  \includegraphics[width=\linewidth]{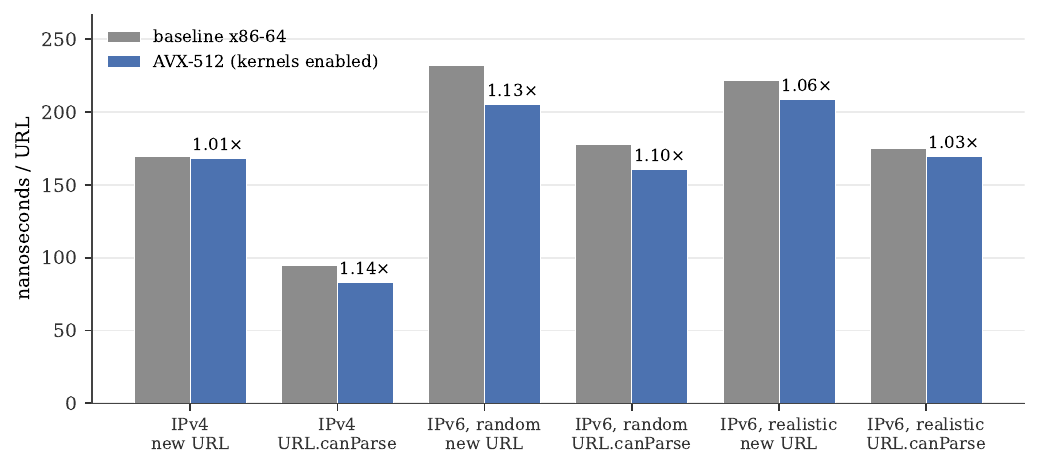}
  \caption{Node.js: nanoseconds per URL (lower is better) for WHATWG URL
  parsing of \num{100000} URLs \texttt{http://\emph{h}/} whose host \emph{h}
  is drawn from each corpus, on the Intel Xeon Gold 6548N. Node.js main
  (\texttt{6e85052f}) with ada including the kernels (\texttt{fe189e52})
  compiled for baseline x86-64, as distributed, and compiled for AVX-512, which
  enables the kernels of Section~\ref{sec:algorithms}. The number above each bar is the speedup.
  Best of five interleaved trials.}%
  \label{fig:node}
\end{figure}

Figure~\ref{fig:node} shows a measurable benefit on IPv6 hosts. With the
kernels, \texttt{new URL} becomes \SI{13}{\percent} faster on random IPv6 hosts
and \SI{6}{\percent} faster on realistic ones; \texttt{URL.canParse}, which
validates without building an object, improves by \SI{14}{\percent} on IPv4
and \SI{10}{\percent} on random IPv6. The gains for \texttt{new URL} on IPv4
(\SI{1}{\percent}) and for \texttt{URL.canParse} on realistic IPv6
(\SI{3}{\percent}) are within the noise of the measurement: on URLs whose host
is a domain name, which never reach the kernels, two builds of the same ada for
different targets differ by up to \SI{6}{\percent}, an effect of code placement
in a large binary. The gain of \texttt{new URL} on realistic IPv6 hosts,
\SI{6}{\percent}, is therefore at the edge of that noise.

The size of the gain is a matter of arithmetic. Hardware counters show
that \texttt{new URL} retires between about \num{2150} and \num{3250} instructions
per call: crossing from JavaScript into C++,
materializing the \texttt{href} string and the component offsets, and
serializing the result. The address parser is a few hundred of those. On random
IPv6 hosts the kernels remove \num{460} instructions per URL (from \num{3250}
to \num{2780}, \SI{14}{\percent}) and \num{117} of \num{864} cycles; on the
realistic corpus they remove \num{230} instructions and \num{43} cycles; on
IPv4 hosts they remove \num{90} instructions, and no cycles that we can
measure. A profile also showed that the scalar routine that re-serializes the
parsed address in canonical form, together with its heap allocation, costs at
least as much as the parse. Since every address in that corpus is
already canonical, the serialization could be skipped; that is future work for
ada. Finally, because ada selects the kernels at compile time---they require
AVX-512BW and VL, VBMI and VBMI2, and use VNNI for the reduction when it is
available---they are present
whenever Node.js is built for such a target, as source-based distributions
such as Gentoo do with \texttt{-march=native}, but not in the baseline x86-64
binaries distributed by nodejs.org and most binary distributions.

\section{Portability to ARM}%
\label{sec:arm}

ARM processors are increasingly important on both clients and servers, and it
is natural to ask how much of our design carries over to them. Nearly every
64-bit ARM processor has NEON, which operates on \num{128}-bit registers; some
server processors also have SVE or SVE2, whose register width is
implementation-defined. The three kernels fare differently.

The table-driven IPv4 kernel is the easiest to port, because the
\num{16}-byte register is the natural NEON width: the shape is computed in the
general-purpose registers, the table lookup and the dot product have direct
NEON counterparts; the main missing piece is the masked load. The base ARMv8
instruction set has no \texttt{pext} (SVE2 has one, \texttt{bext}, in an
optional extension), but the five bits of the head index can be gathered by an
\emph{and} with the mask followed by a multiplication by a constant chosen so
that the partial products move the five bits next to each other without
colliding, and a shift. The
table lookup \texttt{vqtbl1q\_u8} returns zero for any index outside $[0,15]$,
playing the role of the \texttt{0x80} control byte of \texttt{pshufb}. NEON has
no \texttt{gf2p8affineqb}, but the lower bounds take two or three vector
operations on the pattern, or can be stored in the table beside it, and the
range check is a pair of unsigned comparisons. The dot-product instruction \texttt{udot},
optional since ARMv8.2-A and mandatory since ARMv8.4-A, multiplies four bytes by
four bytes and accumulates the sum into a \num{32}-bit lane, as
\texttt{vpdpbusd} does.

The table-free IPv4 kernel and the IPv6 kernel are harder to port, because they
rely on byte-granular compression (\texttt{vpcompressb}), which NEON does not
provide. Compression can be emulated,
for example by iterating over the set bits of the delimiter mask with a
count-trailing-zeros instruction, or with tables of shuffle controls indexed by
\num{8}-bit fragments of the mask. Either way, the emulation lengthens the
dependency chain that the AVX-512 kernels keep short, and the table-based
version reintroduces the memory footprint that the table-free kernel is designed
to avoid. The IPv6 kernel must, in addition, spread a \num{45}-byte address over
three \num{16}-byte registers, and replace the single \num{128}-entry
\texttt{vpermi2b} by a pair of \num{64}-entry lookups
(\texttt{vqtbl4q\_u8} and \texttt{vqtbx4q\_u8}) per register, or by
arithmetic. We leave the design and measurement of NEON kernels to future
work. SVE and SVE2 have a compaction instruction
(\texttt{compact}), but only for \num{32}-bit and \num{64}-bit elements; SVE2.2
extends it to bytes, but to our knowledge no SVE2.2 hardware is yet available.

\section{Conclusion}%
\label{sec:conclusion}

Parsing the textual form of an IP address is a small but pervasive operation, and
the standard library functions are inefficient, spending hundreds to
thousands of instructions per address. Because an IPv4 address fits in a
\num{128}-bit register and an IPv6 address in a \num{512}-bit register, the whole
address can be parsed with a handful of SIMD instructions. On current Intel and
AMD processors with AVX-512, our routines parse an IPv4 address in
\numrange{7.5}{9.6}~cycles, and an IPv6 address in \numrange{13}{18}~cycles when
the addresses are drawn uniformly at random, or \numrange{28}{32}~cycles on a
corpus whose textual shapes follow real traffic. That is \numrange{10}{16} times
faster than \texttt{inet\_pton} for IPv4. For IPv6 the factor is about ten on
the traffic-like corpus and \numrange{30}{49} on uniformly random addresses,
while \texttt{getaddrinfo} is left behind by a factor of \numrange{19}{71}. The
corpus matters more than one might expect, and we would encourage future work
to report both: uniformly random IPv6 addresses never contain a \texttt{::} or
an embedded IPv4 literal, so they measure one branch of a parser that has
three. So does the order in which a benchmark visits its corpus: processors
learn the branches of a sequence of tens of thousands of addresses, so a
benchmark should present them in a new order on every pass. Our
performance-counter analysis attributes the speedup to two compounding
effects: a six- to \num{66}-fold reduction in retired instructions against
\texttt{inet\_pton}, \texttt{getaddrinfo} and the parsing libraries, and about
twice the instruction-level parallelism. For IPv4, reading the layout of the
address off bit~4 of a few characters with \texttt{pext}, and validating it
with one range check per lane, yields a parser \numrange{1.25}{1.9} times
faster than the fastest known SSE parser while reading no bytes past the
address. We also report a table-free variant that computes the digit placement
instead of looking it up: in a hot loop it gives up \SIrange{8}{25}{\percent}
of throughput, but it carries no table, and once the tables no longer stay
resident between parses it is the faster of the two, by \numrange{29}{44}~cycles
per parse. Which parser is right therefore depends on how often the caller
parses an address, a question a throughput table cannot answer on its own.
For IPv6, filling the tail of the masked load with colons, clamping the gather
indices instead of masking them, placing the fields of a compressed address
directly, and parsing an embedded IPv4 quad with the vectorized IPv4 kernel
without leaving the registers are the ingredients that bring the parser to
\SIrange{195}{349}{\Mvs} on random addresses and \SIrange{110}{159}{\Mvs} on
the realistic corpus. In both families a scalar fallback handles what the SIMD arms do not: for
IPv4 the permissive octal, hexadecimal and short forms of the WHATWG grammar,
which \texttt{inet\_pton} rejects; for IPv6 the lengths outside $[2,45]$ and the
embedded quads that the vector path cannot settle, on which the fallback
matches \texttt{inet\_pton}.

Our functions are part of the ada URL parsing library. In turn, this library is used by the popular Node.js JavaScript runtime, and by other important systems. Measured through Node.js's \texttt{URL} class, the kernels make parsing a URL with an IP-literal host up to \SI{13}{\percent} faster and validating one up to \SI{14}{\percent} faster, the rest of the cost being the runtime and the serialization of the URL\@. Future work should seek to implement our approach in other systems, such as standard C libraries.
Porting the kernels to ARM processors, as discussed in Section~\ref{sec:arm},
is also of interest: the comparison, table lookup and dot product of the
table-driven IPv4 kernel have direct NEON counterparts, but NEON has no masked
load, whereas the table-free IPv4 kernel and the IPv6 kernel await a fast byte
compression.

\section*{Data Availability Statement}
The source code of our parsers, the tests, the corpus generators and the
benchmark harness are publicly available at
\url{https://github.com/lemire/simdip}. The raw benchmark measurements are
available from the corresponding author on request. Adiga's
parsers~\cite{adiga2026ipv4}, used in the comparison of
Section~\ref{sec:prior}, were shared with us privately and are not
redistributed.

\section*{Acknowledgments}
Our work builds on the work of Wojciech Mu\l{}a
(SSE IPv4)~\cite{mula2023ipv4}, Shreesh Adiga (AVX-512 parsers)~\cite{adiga2026ipv4},
the \texttt{simdzone} authors at NLnet Labs (branchless SSE
IPv4)~\cite{simdzone,koekkoek2025dns}, and Peter Fors (AVX-512
IPv6)~\cite{fors2026ipv6}. We thank them for making their code available.
We thank the anonymous reviewers for their comments, which improved the
paper, and in particular for suggesting \texttt{pext}, which led us to the
table-driven kernel of Section~\ref{sec:simd-ipv4}. That kernel builds on work
by Giuseppe Cesarano, who applied \texttt{pext} to bit~4 of the characters of an
IPv4 address in the ada library.

\bibliography{ref}

\clearpage
\appendix

\section{The SIMD Kernels}%
\label{sec:appendix}

This appendix gives the three kernels of Section~\ref{sec:algorithms}, benchmarked in Section~\ref{sec:experiments}.
The code is simplified for exposition: we omit the qualifiers, compiler hints
and macros of the shipped source, and the explanatory comments; we compiled
the code as printed and checked that it returns exactly what the shipped source
returns, on all $2^{32}$ IPv4 addresses and on millions of other strings (the
\texttt{appendix\_check} program of our software). The
full sources, the compile-time table builder, the tests and the benchmark
harness are available at \url{https://github.com/lemire/simdip}. All three
return \num{1} on success. The two IPv4 kernels otherwise defer to the WHATWG
parser (Section~\ref{sec:problem}), so that the combined function accepts the
permissive grammar, a superset of what \texttt{inet\_pton} accepts. The IPv6
kernel defers to a reference that matches \texttt{inet\_pton} for lengths
outside $[2,45]$ and for the embedded-IPv4 cases it cannot settle; a dot-free
string that its core rejects is reported invalid. The helper \texttt{load} reads \num{16}~bytes, and
\texttt{load512} reads \num{64}. The vector constants are global arrays rather
than constant expressions, so that the compiler uses them as memory operands
instead of rebuilding them inside a loop.

\subsection{Table-driven IPv4}%
\label{sec:code-ipv4-table}

Figure~\ref{fig:code-ipv4-table} is the parser of Figure~\ref{fig:ipv4-table}.
It has four parts, taken in order.

\emph{(1) The shape.} The two overlapping \num{4}-byte loads at offsets \num{0}
and~\num{3} assemble characters \num{0} to~\num{6} in one \num{64}-bit word, and
\texttt{\_pext\_u64} with the mask \texttt{bit4} keeps bit~4 of characters
\num{1}, \num{3}, \num{4}, \num{5} and~\num{6}. Applied to the \num{4}-byte load
at $\texttt{len}-5$, the same mask, of which only bytes \num{1} and~\num{3}
fall in a \num{32}-bit word, keeps bit~4 of characters $\texttt{len}-4$ and
$\texttt{len}-2$. The length test guarantees $7 \le \texttt{len} \le 15$, so all
three loads lie inside the string. The \texttt{select} table stores twice the
index of the pattern; the shipped source uses the doubled value directly as a
scaled address.

\emph{(2) The masked load.} \texttt{\_mm\_maskz\_loadu\_epi8} reads exactly
\texttt{len} bytes and zeroes the other lanes; its mask comes from a
\num{16}-entry table.

\emph{(3) Shuffle and reduce.} Adding \texttt{0xD0} subtracts the
character~\texttt{`0'} from every lane. The pattern places each octet as
$[\text{hundreds},\text{tens},\text{ones},\text{dot}]$; a \texttt{0x80} control
byte makes \texttt{pshufb} emit a zero, so a one- or two-digit octet is
left-padded for free. A single VNNI dot product multiplies those bytes by
$\{100,10,1,0\}$ and sums each octet into its own \num{32}-bit lane.

\emph{(4) Validation.} \texttt{gf2p8affineqb} with the matrix
\texttt{k\_matrix} maps each pattern byte to its lower bound: result bit~$i$ is
the parity of the byte \emph{and} row $7-i$ of the matrix, so bit~0 copies the
lead-digit flag (bit~4) and bits \num{1} to~\num{7} copy the dot flag (bit~5),
giving \num{1}, \texttt{0xFE} or~\num{0}. \texttt{k\_upper} holds \num{9}, and
\texttt{0xFE} in the dot lanes \num{7}, \num{11} and~\num{15}. The last test,
under the same running mask, requires the three upper bytes of every octet sum
to be zero. The fast path ends with a single branch. The strict function
returns \num{0} for anything it declines; the permissive one, at the end of the
listing, hands those strings to the scalar WHATWG parser, and the IPv6 parser
calls the strict one for an embedded quad.

\begin{figure}[tp]
\begin{lstlisting}
struct tables_t {                          // built and proven at compile time
  uint8_t pattern[82][16];                 // 81 shapes and a poison entry
  uint8_t select[32 * 36];                 // [head bits][len - 7][tail bits]
  uint16_t load_mask[16];
};
constexpr tables_t tables = make_tables();
uint8_t k_minus_zero[16] = {0xD0, 0xD0, 0xD0, 0xD0, 0xD0, 0xD0, 0xD0, 0xD0,
                            0xD0, 0xD0, 0xD0, 0xD0, 0xD0, 0xD0, 0xD0, 0xD0};
uint8_t k_weights[16] = {100, 10, 1, 0, 100, 10, 1, 0, 100, 10, 1, 0, 100, 10, 1, 0};
uint8_t k_upper[16] = {9, 9, 9, 9, 9, 9, 9, 0xFE, 9, 9, 9, 0xFE, 9, 9, 9, 0xFE};
uint8_t k_high24[16] = {0, 0xFF, 0xFF, 0xFF, 0, 0xFF, 0xFF, 0xFF,
                        0, 0xFF, 0xFF, 0xFF, 0, 0xFF, 0xFF, 0xFF};
uint8_t k_pack[16] = {12, 8, 4, 0, 0x80, 0x80, 0x80, 0x80,
                      0x80, 0x80, 0x80, 0x80, 0x80, 0x80, 0x80, 0x80};
uint64_t k_matrix = 0x1020202020202020;
uint64_t bit4 = 0x0010101010001000;        // bit 4 of chars 1, 3, 4, 5, 6

__m128i load(const void *p) { return _mm_loadu_si128((const __m128i *)p); }

// Strict dotted quad: returns 0 for anything else.
int parse_ipv4_avx512_pext_strict(const char *data, size_t len, uint32_t *out) {
  if (len < 7 || len > 15) return 0;
  uint32_t a0, a1, b;
  memcpy(&a0, data, 4);
  memcpy(&a1, data + 3, 4);
  memcpy(&b, data + len - 5, 4);
  uint64_t head = _pext_u64(a0 | (uint64_t)a1 << 24, bit4);  // a and b
  uint64_t tail = _pext_u64(b, bit4);                         // d
  uint8_t g = tables.select[head * 36 + (len - 7) * 4 + tail] / 2;
  __m128i pattern = load(tables.pattern[g]);
  __m128i raw = _mm_maskz_loadu_epi8(tables.load_mask[len], data);
  __m128i lanes = _mm_shuffle_epi8(_mm_add_epi8(raw, load(k_minus_zero)), pattern);
  __m128i sums = _mm_dpbusd_epi32(_mm_setzero_si128(), lanes, load(k_weights));
  __m128i lower = _mm_gf2p8affine_epi64_epi8(pattern, _mm_set1_epi64x(k_matrix), 0);
  __mmask16 good = _mm_cmpge_epu8_mask(lanes, lower);
  good = _mm_mask_cmple_epu8_mask(good, lanes, load(k_upper));
  good = _mm_mask_testn_epi8_mask(good, sums, load(k_high24));  // octets <= 255
  if (good != 0xFFFF) return 0;
  _mm_storeu_si32(out, _mm_shuffle_epi8(sums, load(k_pack)));
  return 1;
}

// The permissive WHATWG grammar: the scalar parser takes what the kernel declines.
int parse_ipv4_avx512_pext(const char *data, size_t len, uint32_t *out) {
  return parse_ipv4_avx512_pext_strict(data, len, out) || parse_ipv4_ada(data, len, out);
}
\end{lstlisting}
\caption{The table-driven AVX-512 IPv4 kernel (Section~\ref{sec:simd-ipv4},
Figure~\ref{fig:ipv4-table}). }%
\label{fig:code-ipv4-table}
\end{figure}

\subsection{Table-free IPv4}%
\label{sec:code-ipv4-tablefree}

Figure~\ref{fig:code-ipv4-tablefree} computes the digit placement instead of
looking it up, and so carries no table: besides the input, it reads twelve
\num{16}-byte constants. It is the parser drawn in
Figures~\ref{fig:ipv4-tf-index} and~\ref{fig:ipv4-tf-gather}.

Three details are worth pointing out. First, the tail of the masked load is
filled with \texttt{`.'} and the comparison is limited to lanes \num{0}
to~\texttt{len} (the mask $2\cdot\texttt{live}+1$): the terminator at
\texttt{len} is then a real dot, and the mask never has to be rebuilt from a
general-purpose register---which matters because \texttt{vpcompressb} is the
longest-latency instruction on the path.

Second, the index construction. Compressing $[1,2,\dots,16]$ rather than
$[0,1,\dots,15]$ makes the compressed vector zero exactly where there is no
delimiter, so the fifth byte, used as the start of the first octet, is zero for
a valid address and positive when there is a fourth dot. \texttt{av} holds, per
octet, the sources $e-4$, $e-3$, $e-2$ of its digits and its start $S$;
\texttt{bv} holds $[S,S,S,e-4]$; and the signed comparison $\texttt{av}\ge
\texttt{bv}$ is the write mask of the gather.

Third, the folded checks. The lower bound is one where a hundreds or tens
source equals~$S$: an equality and an \emph{and}. The \texttt{vpternlogd} with
the immediate \texttt{0xF8} computes $\texttt{lanes} \mathbin{|}
((\texttt{sums}\ll 4)\mathbin{\&}\texttt{k[10]})$, which leaves the digit lanes
unchanged for an octet up to \num{255} and puts a byte of at least
\texttt{0x10} in the tens lane otherwise. One masked comparison against~\num{9}
then covers digits, lengths, the dot count and the range. Both IPv4 kernels end
with the same \texttt{vpshufb} and \texttt{vmovd}.

\begin{figure}[tp]
\begin{lstlisting}
uint8_t k[12][16] = {
  {1, 2, 3, 4, 5, 6, 7, 8, 9, 10, 11, 12, 13, 14, 15, 16},     // compress source
  {3, 3, 3, 2, 2, 2, 2, 1, 1, 1, 1, 0, 0, 0, 0, 4},             // av pattern
  {0xFC, 0xFD, 0xFE, 0, 0xFC, 0xFD, 0xFE, 0,                     // av offsets
   0xFC, 0xFD, 0xFE, 0, 0xFC, 0xFD, 0xFE, 0},                    //   -4 -3 -2 0
  {3, 3, 3, 0, 7, 7, 7, 4, 11, 11, 11, 8, 15, 15, 15, 12},       // bv from av
  {0, 0, 0xFF, 0xFF, 0, 0, 0xFF, 0xFF,                           // fill
   0, 0, 0xFF, 0xFF, 0, 0, 0xFF, 0xFF},
  {'.', '.', '.', '.', '.', '.', '.', '.', '.', '.', '.', '.', '.', '.', '.', '.'},
  {0xD0, 0xD0, 0xD0, 0xD0, 0xD0, 0xD0, 0xD0, 0xD0,               // -'0'
   0xD0, 0xD0, 0xD0, 0xD0, 0xD0, 0xD0, 0xD0, 0xD0},
  {100, 10, 1, 0, 100, 10, 1, 0, 100, 10, 1, 0, 100, 10, 1, 0},  // weights
  {1, 1, 0, 0, 1, 1, 0, 0, 1, 1, 0, 0, 1, 1, 0, 0},              // lead-digit bound
  {9, 9, 9, 9, 9, 9, 9, 9, 9, 9, 9, 9, 9, 9, 9, 9},              // upper bound
  {0, 0xF0, 0xFF, 0xFF, 0, 0xF0, 0xFF, 0xFF,                     // bytes of sums << 4
   0, 0xF0, 0xFF, 0xFF, 0, 0xF0, 0xFF, 0xFF},                    //   that must be 0
  {12, 8, 4, 0, 0x80, 0x80, 0x80, 0x80,                          // pack
   0x80, 0x80, 0x80, 0x80, 0x80, 0x80, 0x80, 0x80}};

__m128i load(const void *p) { return _mm_loadu_si128((const __m128i *)p); }

int parse_ipv4_avx512_notab11(const char *data, size_t len, uint32_t *out) {
  if (len < 7 || len > 15) return parse_ipv4_ada(data, len, out);
  uint32_t live = _bzhi_u32(0xFFFF, len);                         // lanes 0..len-1
  __m128i raw = _mm_mask_loadu_epi8(load(k[5]), live, data);      // '.' past the end
  __mmask16 m = _mm_mask_cmpeq_epi8_mask(2 * live + 1, raw, load(k[5]));
  __m128i c = _mm_maskz_compress_epi8(m, load(k[0]));             // where octets start
  __m128i av = _mm_add_epi8(_mm_shuffle_epi8(c, load(k[1])), load(k[2]));
  __m128i bv = _mm_shuffle_epi8(av, load(k[3]));
  __mmask16 inside = _mm_cmpge_epi8_mask(av, bv);
  __m128i digits = _mm_add_epi8(raw, load(k[6]));
  __m128i lanes = _mm_mask_shuffle_epi8(load(k[4]), inside, digits, av);
  __m128i sums = _mm_dpbusd_epi32(_mm_setzero_si128(), lanes, load(k[7]));
  __m128i lower = _mm_and_si128(_mm_cmpeq_epi8(av, bv), load(k[8]));
  __m128i check = _mm_ternarylogic_epi32(lanes, _mm_slli_epi16(sums, 4), load(k[10]), 0xF8);
  __mmask16 good = _mm_cmpge_epu8_mask(lanes, lower);
  good = _mm_mask_cmple_epu8_mask(good, check, load(k[9]));
  if (good != 0xFFFF) return parse_ipv4_ada(data, len, out);
  _mm_storeu_si32(out, _mm_shuffle_epi8(sums, load(k[11])));
  return 1;
}
\end{lstlisting}
\caption{The table-free AVX-512 IPv4 kernel (Section~\ref{sec:simd-ipv4},
Figures~\ref{fig:ipv4-tf-index} and~\ref{fig:ipv4-tf-gather}).}%
\label{fig:code-ipv4-tablefree}
\end{figure}

\subsection{IPv6}%
\label{sec:code-ipv6}

Figures~\ref{fig:code-ipv6} and~\ref{fig:code-ipv6-wrap} are the IPv6 parser
drawn in Figures~\ref{fig:ipv6-layout} and~\ref{fig:ipv6-gather}. The wrapper
sends any length outside $[2,45]$ straight to the scalar reference. When the core
returns \num{0}, the wrapper looks for a dot: without one, the string is
invalid; with one, it goes to the embedded-IPv4 routine of
Section~\ref{sec:simd-ipv6}, and what that routine declines goes to the scalar
reference.

\emph{Load and translate.} As in the table-free IPv4 kernel the tail of the
masked load is filled with the delimiter, here \texttt{`:'}, so the colon mask
already carries the terminator. One \texttt{vpermi2b} over the \num{128}-entry
table \texttt{hex\_lo}, \texttt{hex\_hi} maps a hexadecimal character to its
value, a colon to \texttt{0x00} and every other byte to \texttt{0x80}; the sign
bit of the result is therefore the invalid-character flag. Mapping the colon to
zero rather than to \texttt{0x80} is what lets a clamped index read a zero
nibble; validation cannot tell the difference because the non-hexadecimal test
excludes the colon positions. Since \texttt{vpermi2b} uses only the low seven
index bits, a byte such as \texttt{0xC1} would alias \texttt{`A'}; the
\texttt{vpternlogd} folds that guard into the same sign-bit scan by computing
$\textit{nib}\mathbin{|}(v\mathbin{\&}\texttt{0x80})$.

\emph{Layout.} \texttt{comp} is the vector of colon offsets, that is the field
ends; \texttt{prev} is the same vector shifted one lane up with $-1$ in lane~0
(\texttt{lane0\_minus1}); their difference \texttt{w1} is every field's width,
offset by one. On the clean arm the fields are the eight groups. On the
\texttt{::} arm, \texttt{head} counts the fields before the \texttt{::}, and
\texttt{t} holds $c-7+j$ for each slot~$j$; the two comparisons give the slots
that take a field from the head and from the tail, \texttt{field} names the
field, and two \texttt{pshufb} under the union of the two masks fetch the ends
and the clamp targets, with $-1$ for the inserted groups.

\emph{Gather and fold.} \texttt{gather\_store} broadcasts each group's end over
four lanes, adds $[-4,-3,-2,-1]$, and takes a signed byte maximum against the
clamp targets. Clamping rather than masking is what removes the write mask from
the gather. One \texttt{vpmaddubsw} against \texttt{0x0110} folds each adjacent
nibble pair $(a,b)$ into $16a+b$, and one \texttt{vpmovwb} truncates the sixteen
words to the sixteen output bytes and stores them.

\emph{Validation.} The clean arm requires seven colons and widths of one to four
digits: the width test subtracts two from the offset-by-one widths and compares
the result against \texttt{wmax8}, which holds \num{3} in the eight group lanes
and \num{255} in the others. The \texttt{::} arm requires no byte with the high
bit set, no non-hexadecimal byte, at most one \texttt{::}, at most seven groups,
no group longer than four digits, and no colon at either end outside the
\texttt{::}.

\emph{Embedded IPv4.} \texttt{parse\_embedded\_ipv4} accepts only dots after the
last colon, parses the quad with the strict table-driven IPv4 kernel, replaces
the lanes from the quad on by colons, and writes \texttt{`0'} at the first and
third of them: the register then holds \texttt{X:0:0}, which the core parses.
The four bytes of the quad overwrite bytes \num{12} to~\num{15} of the result.

\begin{figure*}[tp]
\begin{lstlisting}
// The core, on a vector holding the address and ':' in the lanes >= len.
int parse_ipv6_core(__m512i v, size_t len, uint8_t *out) {
  uint64_t live = _bzhi_u64(~0ull, len);
  uint64_t mc = _mm512_cmpeq_epi8_mask(v, _mm512_set1_epi8(':'));
  __m512i nib = _mm512_permutex2var_epi8(load512(hex_lo), v, load512(hex_hi));
  __m128i comp = _mm512_castsi512_si128(_mm512_maskz_compress_epi8(mc, load512(iota64)));
  __m128i prev = _mm_or_si128(_mm_bslli_si128(comp, 1), load(lane0_minus1));
  __m128i w1 = _mm_sub_epi8(comp, prev);                    // field width + 1
  uint64_t dc = mc & (mc >> 1) & (live >> 1);               // first colon of a "::"
  if (dc == 0) {                                            // eight groups
    gather_store(comp, prev, nib, out);
    __m512i fused = _mm512_ternarylogic_epi32(nib, v, _mm512_set1_epi8(0x80), 0xF8);
    uint64_t bad = _mm512_movepi8_mask(fused) & ~mc;        // not hexadecimal
    bad |= _mm_cmpgt_epu8_mask(_mm_sub_epi8(w1, _mm_set1_epi8(2)), load(wmax8));
    return _mm_popcnt_u64(mc & live) == 7 && bad == 0;
  }
  uint32_t c = _mm_popcnt_u64(mc & live);                   // "::": direct placement
  uint32_t head = _mm_popcnt_u64(mc & (dc - 1)) + (dc > 1); // fields before "::"
  __m128i j = load(iota16), h = _mm_set1_epi8(head);
  __m128i t = _mm_add_epi8(j, _mm_set1_epi8(c - 7));        // field counted from the end
  __mmask16 from_head = _mm_cmpgt_epi8_mask(h, j), from_tail = _mm_cmpge_epi8_mask(t, h);
  __m128i field = _mm_mask_mov_epi8(t, from_head, j);
  __mmask16 real = from_head | from_tail;                   // else an inserted zero group
  __m128i none = _mm_set1_epi8(-1);
  gather_store(_mm_mask_shuffle_epi8(none, real, comp, field),
               _mm_mask_shuffle_epi8(none, real, prev, field), nib, out);
  uint32_t groups = c - (dc & 1) - ((dc >> (len - 2)) & 1);
  uint64_t bad = _mm512_movepi8_mask(v) | (_mm512_movepi8_mask(nib) & ~mc);
  bad |= _blsr_u64(dc) | (groups > 7);                      // two "::", too many groups
  bad |= _mm_cmpgt_epu8_mask(w1, _mm_set1_epi8(5));         // a group of five digits
  bad |= (mc & 1 & ~dc) | ((mc >> (len - 1)) & 1 & ~(dc >> (len - 2)));  // lone ':'
  return bad == 0;
}

\end{lstlisting}
\caption{The core of the AVX-512 IPv6 parser (Section~\ref{sec:simd-ipv6},
Figures~\ref{fig:ipv6-layout} and~\ref{fig:ipv6-gather}).}%
\label{fig:code-ipv6}
\end{figure*}

\begin{figure*}[t]
\begin{lstlisting}
// "X:d.d.d.d" has the group layout of "X:0:0".
int parse_embedded_ipv4(const char *src, size_t len, __m512i v, uint64_t dots,
                        uint8_t *out) {
  uint64_t colons = _mm512_cmpeq_epi8_mask(v, _mm512_set1_epi8(':')) & _bzhi_u64(~0ull, len);
  if (colons == 0) return 0;
  size_t off = 64 - _lzcnt_u64(colons);                     // just past the last colon
  uint32_t quad;
  if (_tzcnt_u64(dots) < off || !parse_ipv4_avx512_pext_strict(src + off, len - off, &quad))
    return parse_ipv6_scalar(src, len, out);
  v = _mm512_mask_mov_epi8(v, ~_bzhi_u64(~0ull, off), _mm512_set1_epi8(':'));
  v = _mm512_mask_mov_epi8(v, 5ull << off, _mm512_set1_epi8('0'));
  if (!parse_ipv6_core(v, off + 3, out)) return parse_ipv6_scalar(src, len, out);
  memcpy(out + 12, &quad, 4);
  return 1;
}

int parse_ipv6_avx512_direct(const char *src, size_t len, uint8_t *out) {
  if (len < 2 || len > 45) return parse_ipv6_scalar(src, len, out);
  __m512i v = _mm512_mask_loadu_epi8(load512(colons), _bzhi_u64(~0ull, len), src);
  if (parse_ipv6_core(v, len, out)) return 1;
  uint64_t dots = _mm512_cmpeq_epi8_mask(v, _mm512_set1_epi8('.'));
  return dots ? parse_embedded_ipv4(src, len, v, dots, out) : 0;
}
\end{lstlisting}
\caption{The embedded-IPv4 routine and the wrapper of the AVX-512 IPv6 parser
(Section~\ref{sec:simd-ipv6}). \texttt{colons} holds \num{64}~colons.}%
\label{fig:code-ipv6-wrap}
\end{figure*}

\end{document}